%% file: main.tex
\documentclass[aps,prl,twocolumn,superscriptaddress,amsmath,amssymb,floatfix]{revtex4-2}
\usepackage{graphicx}
\usepackage{xcolor}
\usepackage{bm}
\graphicspath{{figures/}}
\usepackage{lineno}  

\usepackage[colorlinks=true,linkcolor=blue,citecolor=blue,urlcolor=blue]{hyperref}

\begin{document}

\title{Single-Cycle Zeptosecond X-Ray Pulse Trains from Free-Electron-Laser Microbunches}

\author{Jinke Xiong}
\affiliation{Shanghai Institute of Applied Physics, 
Chinese Academy of Sciences, Shanghai 201800, China}
\affiliation{University of Chinese Academy of Sciences, 
Beijing 100049, China}

\author{Cheng Yu}
\affiliation{Shanghai Advanced Research Institute, 
Chinese Academy of Sciences, Shanghai 201210, China}

\author{Hanghua Xu}
\affiliation{Shanghai Advanced Research Institute, 
Chinese Academy of Sciences, Shanghai 201210, China}

\author{Chao Feng}
\email{fengc@sari.ac.cn}
\affiliation{Shanghai Advanced Research Institute, 
Chinese Academy of Sciences, Shanghai 201210, China}
\affiliation{Shanghai Key Laboratory of Particle Accelerator Science and Technology, Shanghai 201210, China}

\author{Zhentang Zhao}
\email{zhaozt@sari.ac.cn}
\affiliation{Shanghai Advanced Research Institute, 
Chinese Academy of Sciences, Shanghai 201210, China}

\begin{abstract}

Free-electron-laser (FEL) microbunches naturally have the subattosecond structure needed to probe and control inner-shell dynamics, but slippage merges their radiation into a continuous carrier. We propose using microbunches as independent radiation sources. In a single-period undulator, they emit phase-locked single-cycle zeptosecond X-ray pulses, which an alternating-period undulator amplifies coherently at all harmonics without slippage broadening. Existing FELs need only a short afterburner. Simulations give 656-zs, 1.95-GW pulses every 2.84~as and a keV-spaced harmonic comb.

\end{abstract}

\maketitle

\input{introduction}

\input{s1}

\input{s2}

\input{discussion}

\begin{acknowledgments}
\par\noindent\textit{Acknowledgements}\textemdash This work was supported by the CAS Project for Young Scientists in Basic Research (YSBR-115), and National Natural Science Foundation of China (12625511, 12435011).
\end{acknowledgments}

\bibliography{refs}

\end{document}


\title{Supplemental Material for ``Single-Cycle Zeptosecond X-Ray Pulse Trains from Free-Electron-Laser Microbunches''}
\maketitle
\suppressfloats[t]

\input{sm_s1}
\input{sm_s2}
\input{sm_s3}
\input{sm_s4}
\input{sm_s5}
\input{sm_s6}
\input{sm_s7}
\input{sm_s8}
\input{sm_s9}
\input{sm_s10}

\bibliography{sm_refs}

%% file: introduction.tex
Core-level excitation and relaxation are the first response of matter to X-ray absorption. For K and L shells with binding energies of several keV, the coherent superposition of a core-excited state and the ground state completes one cycle of its quantum phase in about 0.7--3~as, whereas it lasts only about 0.1--2~fs before Auger--Meitner decay or fluorescence fills the hole~\cite{Krause1979,Campbell2001}. Existing measurements, limited by the few-femtosecond period of an external laser field~\cite{Drescher2002,Haynes2021,Li2022} or by X-ray pulse durations of hundreds of attoseconds~\cite{Duris2020,Guo2024,Driver2024}, still average over many such cycles. Resolving, within a single phase cycle, the strongly correlated electron rearrangement and buildup of many-body screening at the birth of a core hole~\cite{Breidbach2005,Kuleff2016}, as well as subattosecond nondipole photoionization delays~\cite{Grundmann2020,Liang2024}, requires coherent keV pulses in the subattosecond, single-cycle regime.

Beyond observation, tens to hundreds of subcycle interactions are needed within the hole lifetime, whether to prolong that lifetime through the quantum Zeno effect~\cite{Misra1977,Itano1990,Kofman2000,Facchi2002} by closely spaced periodic coupling~\cite{VinasBostrom2018} or to suppress ionization-damage cascades~\cite{Neutze2000,Young2010} by driving strong-field Rabi cycling that competes with Auger--Meitner decay~\cite{RohringerSantra2008,Kanter2011}. Subattosecond keV pulses must therefore recur, phase locked, at intervals of a few attoseconds for coherent accumulation and fixed-phase stroboscopic sampling~\cite{Paul2001,Mauritsson2008}. In the frequency domain, such a pulse train corresponds to discrete spectral lines with keV spacing and sub-eV linewidth~\cite{Cavaletto2014}.

In an X-ray free-electron laser (XFEL)~\cite{Emma2010,Huang2007,Kim2017}, the electron beam exchanges energy with copropagating radiation and, compressed by undulator dispersion, gathers spontaneously into current spikes, known as microbunches, spaced by the fundamental wavelength $\lambda_1$ and becoming much narrower than $\lambda_1$ near FEL saturation~\cite{Bonifacio1984,Huang2007,Kim2017}. At subnanometer wavelengths their spacing $T_1=\lambda_1/c$ is a few attoseconds (repetition rate above $10^{17}$~Hz) and their width is subattosecond~\cite{Bonifacio1984,Huang2000,Kim2017}. This time structure, needed for inner-shell probing and control, exists naturally in the microbunches yet is not retained in the radiation field. The reason is slippage in the undulator: radiation moves ahead of the electrons by $\lambda_1$ per undulator period, and after a long undulator the wave trains of hundreds to thousands of microbunches overlap and interfere constructively. A free-electron laser (FEL) owes its longitudinal coherence and narrow linewidth to precisely this overlap~\cite{Bonifacio1984,Saldin2008}, but the overlap also smooths the subattosecond structure of the microbunch train into a continuous carrier.

Schemes for isolated single-cycle pulses have been proposed to counteract the pulse lengthening caused by slippage in multiperiod undulators. A density modulation with chirped spacing is induced by a seed, and the undulator is tapered so that the slippage in each period equals the local spacing. Radiation from the many current peaks then adds constructively at only one position and destructively elsewhere, merging into a single pulse~\cite{Tanaka2015}. A later variant realizes the same principle with a tapered array of alternating single-period radiators and retarders~\cite{RebernikRibic2020}. For ultrashort pulse trains, existing schemes include amplifier mode locking~\cite{Thompson2008,Kur2011,Feng2012,Xiang2012,Dunning2013,Dunning2014,Prat2024,Hu2025} and harmonic synthesis in an externally seeded FEL~\cite{Maroju2020}. Both synthesize the train in the frequency domain from longitudinal modes or seed harmonics emitted in multiperiod resonant undulators. The pulse spacing, set by an external delay, modulation, or seed, is several to several hundred radiation wavelengths. The relative bandwidth of multiperiod resonant emission is inversely proportional to the number of periods. Mode-locked pulses therefore contain roughly as many optical cycles as periods per undulator module~\cite{Dunning2014}, while harmonic synthesis requires increasingly many separately tuned undulator sections as the central-to-seed frequency ratio grows.

\begin{figure}[tbp]
\centering
\includegraphics[width=\columnwidth]{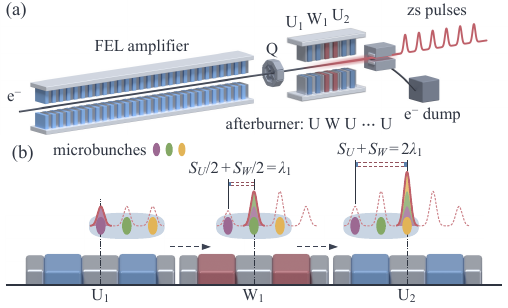}
\caption{(a) Microbunches formed in a high-gain FEL, deflected slightly by offset quadrupoles away from the upstream FEL radiation, enter an alternating-period afterburner undulator (low-$K$ segments U, blue; high-$K$ segments W, red) that delivers a zeptosecond pulse train. (b) Passing through a single undulator period U, the microbunches radiate discrete pulses; between adjacent segment midpoints, the tracked pulse advances by $\lambda_1$ and adds in phase to the pulse newly emitted by the next microbunch ahead.}
\label{fig:scheme}
\end{figure}

 Here, we propose using each microbunch already formed in the FEL as an independent radiation source. A single-period undulator first produces a train of phase-locked single-cycle pulses spaced by $T_1$. An alternating-period undulator, composed of single-period radiating segments of alternating low and high undulator parameter $K$ (Fig.~\ref{fig:scheme}), then amplifies this train coherently. When the slippage between adjacent segment midpoints equals the microbunch spacing, all harmonics are phase matched, so radiation from successive microbunches adds in phase segment by segment. Without external modulation, or harmonic phase shifting, the peak power grows approximately as the square of the number of segments while the pulse width stays on the order of the microbunch width. The carrier-envelope phase (CEP) of the output train is naturally locked, and in the frequency domain the train forms a harmonic frequency comb whose line spacing is the fundamental frequency. The scheme builds on the well-established hardware and operating modes of existing XFELs and adds only a short afterburner undulator downstream of the FEL.

%% file: s1.tex
In the comoving longitudinal coordinate $\zeta$ pointing toward the bunch head, the current of a microbunched beam can be expanded in harmonics of the fundamental wave number $k_1=2\pi/\lambda_1$ as
\begin{equation}
I(\zeta) = I_0\Big[1+2\sum_{h\ge1}|b_h|\cos(h k_1\zeta+\phi_h)\Big],
\label{eq:current}
\end{equation}
where $I_0$ is the mean current and $b_h=|b_h|e^{i\phi_h}$ is the $h$th-harmonic bunching factor. Because the microbunch width $\Delta\zeta_b$, the full width at half maximum (FWHM) of the current spike, is much shorter than $\lambda_1$, the harmonics extend to high order and are nearly in phase at the current peak~\cite{Huang2000}. On-axis radiation from an electron crossing a single-period magnetic field with slippage $S$ has duration $S/c$, and the coherent wave packet emitted by a microbunch has a total length of about $\Delta\zeta_b+S$~\cite{Kim2017}. Microbunches are $\lambda_1$ apart, so adjacent wave packets do not overlap as long as each is markedly shorter than $\lambda_1$. Each microbunch then radiates one pulse independently, and the pulses form a train with spacing $\lambda_1$. A low-$K$ single-period radiating segment U~\cite{Tibai2014,Mak2019} with slippage comparable to $\Delta\zeta_b$ satisfies this condition and also allows the many harmonics in Eq.~(\ref{eq:current}) with wavelengths down to $\Delta\zeta_b$ to radiate coherently at the same time.

Coherently amplifying this pulse train without broadening the pulses requires the radiation from many segments to be phase matched at all harmonics simultaneously. As shown below, this is achieved with an alternating-period undulator in which low-$K$ segments $\mathrm{U}_1,\mathrm{U}_2,\dots$ alternate with high-$K$ single-period radiating segments of larger slippage, $\mathrm{W}_1,\mathrm{W}_2,\dots$ (collectively W, $K_W\gg1$).

\begin{figure}[tbp]
\centering
\includegraphics[width=\columnwidth]{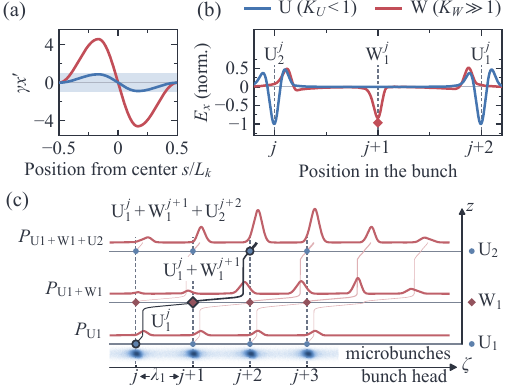}
\caption{Single-period emission and in-phase addition across microbunches. (a) Normalized deflection angle in one segment; light band: $|\gamma x'|\le 1$. (b) On-axis electric field radiated by microbunch $j$ in $\mathrm{U}_1$, $\mathrm{W}_1$, and $\mathrm{U}_2$, calculated from Eq.~(\ref{eq:field}), with the bunch head at right; midpoint pulses $\mathrm{U}_2^{\,j}$, $\mathrm{W}_1^{\,j}$ (diamond), and $\mathrm{U}_1^{\,j}$ coincide with microbunches $j$, $j+1$, and $j+2$ (vertical dashed lines), respectively. (c) On-axis power $P$ radiated by four microbunches at the exits of $\mathrm{U}_1$, $\mathrm{W}_1$, and $\mathrm{U}_2$ (bottom to top); thin lines: pulse slippage paths toward the bunch head; dark line: path of $\mathrm{U}_1^{\,j}$; black-edged markers: its emission and additions to $\mathrm{W}_1^{\,j+1}$ and $\mathrm{U}_2^{\,j+2}$.}
\label{fig:field}
\end{figure}

Phase matching requires that W, like U, emit a single pulse markedly shorter than $\lambda_1$ and of the same electric-field polarity, and that the radiation advance by exactly $\lambda_1$ between the emission sites of adjacent segments (the phase of harmonic $h$ then advances by $2\pi h$). On-axis pulse width and polarity are governed by the far field of a single electron. Because the microbunch transverse size greatly exceeds $\gamma\lambda/(2\pi)$ for Lorentz factor $\gamma$ and radiation wavelength $\lambda$, coherent radiation is confined to a near-axis cone much narrower than $1/\gamma$. An electron with deflection angle $x'$ produces, at distance $r$ on axis, the far field
\begin{equation}
E_x(t)\simeq\frac{e\gamma}{4\pi\varepsilon_0 c\,r}\,\frac{\mathrm{d}}{\mathrm{d}t}\Big(\frac{2\gamma x'}{1+\gamma^2x'^2}\Big),
\label{eq:field}
\end{equation}
where $t$ is the observer time. Owing to relativistic forward beaming, the on-axis field is appreciable only for $|x'|\le 1/\gamma$. A single-period segment with undulator parameter $K_k$ and length $L_k$ ($k=U,W$) has slippage
\begin{equation}
S_k = \int_0^{L_k}\Big(\frac{1}{\beta_z}-1\Big)\mathrm{d}z \simeq \frac{L_k}{2\gamma^2}\big(1+\langle\gamma^2 x'^2\rangle_k\big),
\label{eq:slip}
\end{equation}
where $\beta_zc$ is the electron longitudinal velocity and $\langle\cdot\rangle_k$ denotes the segment average; $S_k$ increases with the mean-square deflection angle set by $K_k$. For $K_U<1$ in U, $|x'|$ stays below $1/\gamma$ throughout [Fig.~\ref{fig:field}(a)], so the electron radiates toward the on-axis observer along its entire path and produces a single continuous waveform. We denote by $\mathrm{U}_m^{\,j}$ the on-axis pulse emitted by microbunch $j$ in $\mathrm{U}_m$ ($m=1,2,\dots$). The pulse $\mathrm{U}_1^{\,j}$ from the single undulator period $\mathrm{U}_1$ is nearly single-cycle [Fig.~\ref{fig:field}(b); $P_\mathrm{U1}$ in Fig.~\ref{fig:field}(c)]. In the high-$K$ segment W ($K_W\gg1$), the deflection angle and slippage are larger, yet nearly all slippage accumulates where $|x'|>1/\gamma$. Appreciable on-axis radiation is emitted only near the entrance, exit, and midpoint, where the deflection angle is close to zero [Fig.~\ref{fig:field}(a)]. At the midpoint of W the magnetic field is strongest and $x'$ crosses zero fastest, and the pulse emitted there (the W pulse $\mathrm{W}_m^{\,j}$) has a width comparable to that of the microbunch and a field amplitude comparable to that of the U pulse. When the midpoint magnetic fields of U and W point in the same direction, the two kinds of pulses have the same electric-field polarity by Eq.~(\ref{eq:field}) [Fig.~\ref{fig:field}(b)].

When the magnetic field of each segment is mirror symmetric about its midpoint and the orbit closes within the segment, Eq.~(\ref{eq:field}) gives an on-axis waveform (including entrance and exit components) symmetric about the time the electron passes the midpoint. For all harmonics, the radiation of a segment is then equivalent to emission from its midpoint (proof in the Supplemental Material~\cite{SuppMat}). The slippage between adjacent segment midpoints is $S_U/2+S_W/2$; choosing
\begin{equation}
S_U + S_W = 2\lambda_1
\label{eq:sync}
\end{equation}
sets this slippage to exactly $\lambda_1$ (for higher integer multiples, see Ref.~\cite{SuppMat}), so that the radiation is phase matched across microbunches at all harmonics simultaneously. By Eq.~(\ref{eq:sync}), between the midpoints of $\mathrm{U}_1$ and $\mathrm{W}_1$ the pulse $\mathrm{U}_1^{\,j}$ slips ahead by $\lambda_1$, from microbunch $j$ to $j+1$, and adds in phase to $\mathrm{W}_1^{\,j+1}$, emitted at the midpoint of $\mathrm{W}_1$. At the midpoint of $\mathrm{U}_2$, having slipped another $\lambda_1$, it adds in phase to $\mathrm{U}_2^{\,j+2}$ [Figs.~\ref{fig:scheme}(b) and \ref{fig:field}(c)]. In an alternating-period undulator of $N_\mathrm{s}$ segments, the field of each output pulse is the in-phase sum of the midpoint emission of $N_\mathrm{s}$ consecutive microbunches, so the peak power grows approximately as $N_\mathrm{s}^2$. Conversely, the emission of any one microbunch across segments is distributed over successive pulses spaced by $\lambda_1$ [Fig.~\ref{fig:field}(b)], and the pulse width stays comparable to that of $\mathrm{U}_1^{\,j}$.

%% file: s2.tex
The scheme applies to FEL operating modes such as self-amplified spontaneous emission (SASE), enhanced SASE~\cite{Zholents2005,Duris2020}, external seeding~\cite{Hemsing2014}, and self-seeding~\cite{Feldhaus1997,Ratner2015}. Here we take self-seeding, which combines short wavelength with uniform bunching, as an example (comparison with SASE in Ref.~\cite{SuppMat}). In a self-seeded XFEL simulated with Genesis~1.3, version~4~\cite{Reiche1999,Reiche2024}, an 8-GeV, 4-kA, 10-fs electron beam resonant at $\lambda_1=0.85$~nm (photon energy $\hbar\omega_1=1.46$~keV) is extracted before peak fundamental bunching. At the entrance of the afterburner, the fundamental bunching factor is $|b_1|\approx0.49$, the microbunch spacing is $T_1=\lambda_1/c=2.84$~as, and the current-spike FWHM is $363\pm63$~zs (mean $\pm$ rms variation, here and below; parameters in Ref.~\cite{SuppMat}). Before the afterburner, offset quadrupoles (as shown in Fig.~\ref{fig:scheme}) can give the electron beam a small kick that preserves the microbunch structure~\cite{MacArthur2018,Margraf2024}, so that an aperture blocks the upstream FEL radiation propagating straight ahead. To represent a realistic magnetic field with smooth transitions and orbit closure in each 7.5-cm segment, we model U and W each as three half-sine poles with peak-field ratios $+1/2$, $-1$, and $+1/2$. Such a field can be produced with established undulator technology~\cite{SuppMat}. Radiation is computed with the unaveraged three-dimensional (3D) code Puffin~\cite{Campbell2012}, in which we implemented this continuous magnetic field (the code is released with this Letter), and is cross-checked against an independent coherent-summation model~\cite{SuppMat}.

\begin{figure}[tbp]
\centering
\includegraphics[width=\columnwidth]{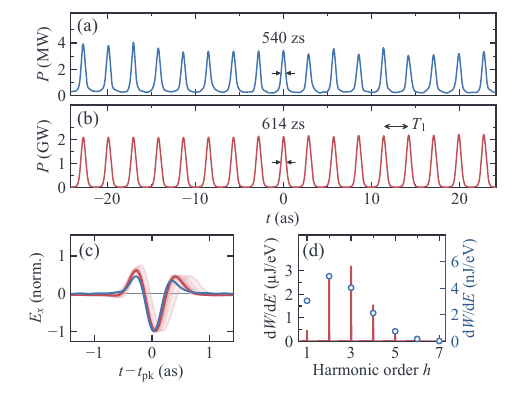}
\caption{Three-dimensional Puffin simulation results after a single U (blue) and at the exit of the alternating-period undulator ($N_\mathrm{unit}=14$, 27 segments; red). (a),(b) Power envelope near the middle of the bunch in a window of about 50~as, with the central-pulse FWHM marked. (c) Normalized on-axis electric fields aligned at the power-peak time $t_\mathrm{pk}$; light curves: all pulses at the exit; thick curves: mean waveforms. (d) Radiation energy spectrum $\mathrm{d}W/\mathrm{d}E$; circles: peaks of the spectral lines after a single U (right axis).}
\label{fig:train}
\end{figure}

For a single-period undulator (a single U, $K_U=0.88$), Eq.~(\ref{eq:slip}) gives the slippage $S_U=0.24\lambda_1\approx1.9\Delta\zeta_b$. This single-period segment alone produces 3234 pulses recurring at equal intervals $T_1$ [Fig.~\ref{fig:train}(a)], with an interpulse background power of about 5\% of the peak. Each fundamental period $T_1$ contains only one pulse, always of the same polarity, so the spectrum is a comb of both odd and even harmonics spaced by $\hbar\omega_1$ [Fig.~\ref{fig:train}(d)]. The power-envelope FWHM is $546\pm45$~zs (about $0.19T_1$, or $0.54T_\mathrm{c}$ at the 4.1-keV spectral centroid of the harmonic comb, where the optical cycle is $T_\mathrm{c}=1.01$~as) [Figs.~\ref{fig:train}(a) and \ref{fig:train}(c)]. The peak power is $4.5\pm1.7$~MW and the pulse energy $3.44\pm1.34$~pJ. Pulse energy, peak power, and FWHM agree with the coherent-summation model to within 1\% on average (about 1\% rms pulse to pulse). The single-segment on-axis waveform is fixed by the symmetric magnetic field~\cite{Tibai2014,Shamuilov2018}, and the microbunch harmonics are nearly in phase at the current peak, so the carrier phase is locked to the envelope peak. The rms CEP variation along the train is only 0.06~rad~\cite{SuppMat}, and arrival-time variations merely shift carrier and envelope together.

This pulse train is amplified coherently in an alternating-period undulator of $N_\mathrm{s}=27$ segments including the single U above ($N_\mathrm{unit}=14$ U--W pairs, final W omitted; total length 2.03~m). Its W segments have $K_W=4.59$ (peak magnetic field 0.98~T) and $S_W=1.76\lambda_1$, as Eq.~(\ref{eq:sync}) requires. At the exit, the pulses still recur at equal intervals $T_1$ [Fig.~\ref{fig:train}(b)]. The peak power rises to $1.95\pm0.53$~GW (about 430 times that of a single U) and the pulse energy to $1.42\pm0.38$~nJ, whereas the FWHM grows only slowly, to $656\pm71$~zs (about $0.23T_1$, or $0.70T_\mathrm{c}$ at the 4.42-keV spectral centroid, where $T_\mathrm{c}=0.935$~as). Across the train, 91\% of the pulses both exceed 1~GW and are shorter than 900~zs (distribution in Ref.~\cite{SuppMat}).

Aligned at their power peaks, the normalized single-cycle electric fields of all pulses in the train coincide closely; within one optical cycle, their rms deviation from the mean waveform is 7\% of the peak [Fig.~\ref{fig:train}(c)]. When Eq.~(\ref{eq:sync}) holds, the pulses remain phase locked after superposition: the rms CEP difference between adjacent pulses is 0.014~rad, and the rms variation over the whole train is 0.14~rad~\cite{SuppMat}. In the frequency domain, interference of the several thousand phase-locked pulses forms a frequency comb of odd and even harmonics at integer multiples of $\hbar\omega_1$, with a linewidth of about 0.4~eV (close to the 0.38-eV transform limit) and 1.46-keV line spacing [Fig.~\ref{fig:train}(d)]. The fundamental line is weak in Puffin, which underestimates the off-axis contribution from W (see below)~\cite{SuppMat}.

\begin{figure}[tbp]
\centering
\includegraphics[width=\columnwidth]{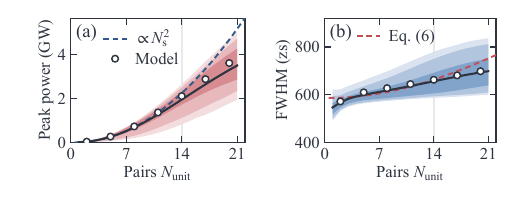}
\caption{Pulse-train evolution along the alternating-period undulator. (a) Peak power and (b) FWHM versus the number of U--W pairs $N_\mathrm{unit}$ (final W omitted; $N_\mathrm{s}=2N_\mathrm{unit}-1$ segments). Shaded bands (light to dark): 90\%, 80\%, and 50\% of pulses; solid black lines and open circles: means of the 3D Puffin simulation and the coherent-summation model, respectively; dashed curves: $N_\mathrm{s}^2$ law normalized to the mean at $N_\mathrm{unit}=5$ in (a) and Eq.~(\ref{eq:width}) fit ($N_\mathrm{unit}=2$--14) in (b); light vertical bands: $N_\mathrm{unit}=14$.}
\label{fig:evolution}
\end{figure}

The output power arises from coherence at two levels: coherent spontaneous emission of the microbunched beam with about $7\times10^4$ electrons per fundamental period (superradiance in Dicke's sense~\cite{Dicke1954}, which gives the single-period undulator its megawatt power), and in-phase field addition across microbunches over the $N_\mathrm{s}$ segments of the alternating-period undulator. Integrating over the diffraction cone of the coherent radiation gives the power of spectral line $h$ averaged over $T_1$,
\begin{equation}
\bar P_h = \frac{Z_0}{8\pi^3}\,\big(I_0|b_h|\big)^2\Big(\frac{\gamma\lambda_1 N_\mathrm{s}}{\sigma_h}\Big)^{\!2}\bar a_h^2\,\eta_h,
\label{eq:power}
\end{equation}
where $Z_0$ is the vacuum impedance, $\sigma_h$ the effective transverse source size, $\bar a_h$ the mean radiative coupling per segment, and $\eta_h$ the correction for dispersive changes in bunching (derivation in Ref.~\cite{SuppMat}); the factors $(I_0|b_h|)^2$ and $N_\mathrm{s}^2$ correspond, respectively, to the two levels above. The peak power is $P_\mathrm{pk}=\sum_{h,h'}c_{hh'}\sqrt{\bar P_h\bar P_{h'}}$, where $c_{hh'}$ is the overlap factor of the far-field angular distributions ($c_{hh}=1$). Substituting Eq.~(\ref{eq:power}) gives 4.7~MW for a single U ($N_\mathrm{s}=1$), close to the simulated 4.5~MW, and 2.22~GW for $N_\mathrm{s}=27$, about 14\% above the simulated 1.95~GW (see Ref.~\cite{SuppMat}). In early segments $\eta_h\approx1$ and the peak power grows as $N_\mathrm{s}^2$. As the intrinsic longitudinal dispersion of the segments, $R_{56,k}=2S_k$~\cite{Huang2007,Kim2017}, accumulates, low-harmonic bunching rises slightly while higher harmonics debunch first at a rate proportional to $h$, so the mean peak power departs gradually from the quadratic law [Fig.~\ref{fig:evolution}(a)]. At the exit, Puffin's pulse energy and peak power are about 13\% and 8\% below those of the coherent-summation model. Most of the energy deficit arises because Puffin's paraxial wave equation omits the charge-density-gradient term and thus underestimates off-axis fundamental radiation from W~\cite{SuppMat}.

Because higher harmonics debunch first, the effective phase-locked bandwidth narrows segment by segment, and the pulse FWHM $\tau$ grows slowly as
\begin{equation}
\begin{gathered}\tau^2(N_\mathrm{s})\approx\tau_0^2+\kappa^2N_\mathrm{s}^2,\\ \tau_0\approx\frac{\sqrt{\ln2}}{\pi}\frac{T_1}{\Delta h_0},\quad \kappa\approx1.92\,T_1\sigma_\delta,\end{gathered}
\label{eq:width}
\end{equation}
where $\Delta h_0$ is the initial effective rms width of the spectral-line field amplitudes in harmonic order, and $\sigma_\delta$ is the relative slice energy spread (derivation in Ref.~\cite{SuppMat}). The spectral width at $N_\mathrm{unit}=2$ gives $\tau_0\approx558$~zs, within 2\% of the simulated mean of 567~zs there. Fitting Eq.~(\ref{eq:width}) to the mean pulse widths for $N_\mathrm{unit}=2$--14 yields an rms deviation of about 1.2\% [Fig.~\ref{fig:evolution}(b)], and the fitted $\kappa$ is of the same order as its estimate in Eq.~(\ref{eq:width}).

%% file: discussion.tex
Since both $\lambda_1$ and the segment slippages $S_k$ scale as $\gamma^{-2}$, Eq.~(\ref{eq:sync}) holds automatically when $\lambda_1$ is tuned via the beam energy, and the afterburner needs no retuning. The pulse spacing and width scale with $\lambda_1$, so the scheme can be tested at longer wavelengths with existing ultrafast techniques.

Each amplified pulse superposes fields from only $N_\mathrm{s}$ consecutive microbunches, a span shorter than a single SASE coherence length (tens to over a hundred radiation wavelengths)~\cite{Saldin2008}. In a single-shot SASE simulation, the mean pulse energy and peak power thus still reach 94\% and 89\% of the self-seeded values, respectively, but SASE spike fluctuations leave about one tenth of the $T_1$ time slots without a usable pulse~\cite{SuppMat}. Self-seeding and external seeding extend phase continuity across the whole bunch. In particular, externally seeded high-gain harmonic generation~\cite{Hemsing2014,Maroju2020} is well suited to a first demonstration of the amplification. The afterburner tolerates relative beam-energy and magnetic-field errors on the order of the Pierce parameter~\cite{Bonifacio1984} (see Ref.~\cite{SuppMat}).

The amplified pulses, averaging 656~zs, are already shorter than half a quantum phase cycle for core-hole states with binding energies below about 3.1~keV, and the CEP of every pulse is naturally locked. These pulses can support subcycle probing and strong-field control of such states~\cite{SuppMat}. The phase-locked odd and even harmonics, which span more than two octaves, can extend the coherent control in the extreme ultraviolet~\cite{Prince2016} to keV inner shells through interference between one-photon ionization by the second harmonic and two-photon ionization by the fundamental (feasibility estimates in Ref.~\cite{SuppMat}). With each microbunch as an independent radiation source, a single-period undulator converts the natural subattosecond structure of the microbunches directly into a train of phase-locked single-cycle zeptosecond X-ray pulses, and an alternating-period undulator then amplifies this train coherently to the gigawatt level. Such a train could push time-domain experiments into a single phase cycle of inner-shell states.

%% file: sm_s1.tex
\section{Radiation of a single-period segment and midpoint equivalence}
\label{sec:segment}

The alternating-period undulator (the afterburner of the main text) consists of low-$K$ single-period radiating segments U ($K_U<1$) alternating with high-$K$ single-period radiating segments W ($K_W\gg1$). Equation~(2) of the main text can be written as $E_x=E_0\,\mathrm{d}f/\mathrm{d}t$, where $t$ is the observer time, $f=2g/(1+g^2)$, $g=\gamma x'$, and $E_0=e\gamma/(4\pi\varepsilon_0cr)$. The function $f$ satisfies $|f|\le1$, with equality at $|g|=1$. For $K<1$, $|g|$ stays below 1 throughout, $f$ varies smoothly, and the electron radiates toward the on-axis observer along its entire path. For $K\gg1$, the deflection angle passes through the range $|g|\le1$ only at the entrance, the midpoint, and the exit, where $f$ changes by $+1$, $-2$, and $+1$, respectively. These changes produce two positive spikes at the ends and a negative main spike at the midpoint. The time integral of each spike is set by the change in $f$ alone; a stronger field produces narrower, taller spikes. Along the rest of the path $|g|\gg1$ and $f$ varies slowly. The on-axis field there is weak but extends over a long observer time, and at low harmonics it partially cancels the contribution of the three spikes.

Let the magnetic field of segment $k$ be mirror symmetric about its midpoint with zero first field integral, and let the electron enter on axis. Let $t_{\mathrm{c},k}$ be the time at which the radiation emitted at the midpoint reaches the observer, and let $\Delta t$ be the arrival time, relative to $t_{\mathrm{c},k}$, of the radiation emitted at any other point of the segment. Both $\Delta t$ and $g$, and hence $f$, are odd functions of the position relative to the midpoint. The spectrum of the segment is therefore
\begin{equation}
\tilde E_k(\omega)=E_0\!\int\! e^{i\omega t}\mathrm{d}f
=E_0e^{i\omega t_{\mathrm{c},k}}\!\int\!\cos(\omega\Delta t)\,\mathrm{d}f
\equiv2hE_0e^{i\omega t_{\mathrm{c},k}}a_k(h),
\label{eq:midpoint}
\end{equation}
where the sine part vanishes because its integrand is odd, $h=\omega/\omega_1$, and the dimensionless radiative coupling $a_k(h)$ is real. Every frequency component has the phase $\omega t_{\mathrm{c},k}$ (plus $\pi$ when $a_k<0$, as for the fundamental of W; see Sec.~\ref{sec:pm}), so for all harmonics the radiation of each segment is equivalent to emission at the moment the electron passes the midpoint. The proof uses only the mirror symmetry and the vanishing first field integral and does not depend on $K$ or on the pole shape. For an observation direction at an angle $\theta$ off axis ($\theta\ll1/\gamma$), the arrival time of the midpoint radiation changes by $x_\mathrm{mid}\theta/c$, where $x_\mathrm{mid}$ is the transverse offset at the midpoint. This delay adds an angle-dependent phase to the radiation pattern of each segment; its effect is estimated in Sec.~\ref{sec:model}. The midpoint radiation of adjacent segments arrives $(S_U+S_W)/(2c)$ apart. Setting this equal to the microbunch spacing $T_1$ advances the phase of harmonic $h$ by $2\pi h$, so that all harmonics are phase matched simultaneously. This matching condition is Eq.~(4) of the main text, $S_U+S_W=2\lambda_1$. As in the main text, the alternating-period undulator consists of $N_\mathrm{unit}$ U--W pairs (final W omitted; $N_\mathrm{s}=2N_\mathrm{unit}-1$ segments). The mean radiative coupling per segment is $\bar a_h=(N_Ua_U+N_Wa_W)/N_\mathrm{s}$, where $N_U$ and $N_W$ are the numbers of U and W segments.

Phase matching also holds when the slippage per pair is $2m\lambda_1$, a higher integer multiple of $2\lambda_1$, and the pulse spacing is still $T_1$. We take $m=1$ because both the dispersion of each pair, $R_{56}=2(S_U+S_W)=4m\lambda_1$, and the field required in W grow with $m$.

%% file: sm_s2.tex
\section{Three-pole magnetic field: ideal field and permanent-magnet structure}
\label{sec:pm}

\begin{figure}[!htb]
\centering
\includegraphics[width=178mm]{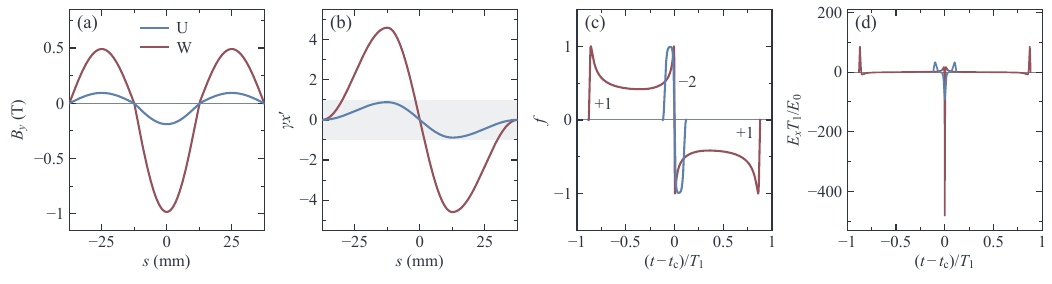}
\caption{Single-period segments in the ideal three-pole field (parameters of Table~\ref{tab:segments}; blue, U; red, W). (a)~On-axis magnetic field versus the coordinate $s$ relative to the segment midpoint. (b)~Normalized deflection angle $\gamma x'$; light band, $|\gamma x'|\le1$. (c)~$f=2\gamma x'/(1+\gamma^2x'^2)$ versus observer time, proportional to the time integral of the single-electron on-axis electric field ($f=E_0^{-1}\!\int\! E_x\,\mathrm{d}t$); the numbers are the changes in $f$ within $|g|\le1$. (d)~Single-electron on-axis electric field. The radiation emitted at the segment midpoint reaches the observer at $t_\mathrm{c}$.}
\label{fig:segment}
\end{figure}

The midpoint equivalence of Sec.~\ref{sec:segment} requires the field of each segment to be mirror symmetric about its midpoint with zero first field integral. For the segments to be joined directly end to end, the deflection angle and the transverse offset must also both return to zero at the exit, and the field must rise and fall smoothly. U and W therefore have the same profile of three half-sine poles with peak-field ratios $+\tfrac12$, $-1$, and $+\tfrac12$ and differ only in field strength. Each pole is $\lambda_w/2$ long, where $\lambda_w$ is a reference period, and a segment has length $L=1.5\lambda_w$. With the origin at the segment entrance,
\begin{equation}
B_y(z)=B_0\,p(k_wz)\sin k_wz,\qquad 0\le k_wz\le3\pi,
\label{eq:field}
\end{equation}
where $p=1$ for the central pole and $p=\tfrac12$ for the end poles, $k_w=2\pi/\lambda_w$, and $K=eB_0/(m_eck_w)$. The normalized deflection angle $\gamma x'$ rises to $K$ in the first pole, crosses zero at the center of the central pole, and returns to zero in the third pole [Fig.~\ref{fig:segment}(b)]. The first and second field integrals vanish, so the deflection angle and the transverse offset are both zero at the exit, independently of $\gamma$, and the segments can be joined end to end~\cite{Tibai2014,Mak2019}. For this field, including the entrance angles, the slippage of Eq.~(3) of the main text becomes
\begin{equation}
S=\frac{L}{2\gamma^2}\Big(1+\frac{5}{12}K^2\Big)+\frac{L}{2}\big(x_0'^2+y_0'^2\big),
\label{eq:slip}
\end{equation}
where $x_0'$ and $y_0'$ are the entrance angles. Table~\ref{tab:segments} lists the parameters of the U and W segments. At the fundamental, the slowly varying part of the W waveform and its two end spikes together outweigh the midpoint spike [Sec.~\ref{sec:segment} and Fig.~\ref{fig:segment}(c)], which reverses the sign of the fundamental coupling of W relative to U; the mean coupling $\bar a_1$ is 0.039 (Table~\ref{tab:coupling}).

\begin{table}[!htb]
\caption{Parameters of the U and W segments (ideal three-pole field; $\lambda_w=5$~cm, $L=7.5$~cm, design Lorentz factor $\gamma=15644.91$, $\lambda_1=0.851529$~nm). The slippages are calculated for an electron entering on axis; their sum, $1.9991\lambda_1$, becomes $2\lambda_1$ when the mean entrance-angle term of Eq.~(\ref{eq:slip}) is added.}
\label{tab:segments}
\centering\begin{minipage}{0.62\textwidth}
\begin{ruledtabular}
\begin{tabular}{lcc}
 & U & W\\
\hline
$K$ & 0.8826 & 4.592\\
Main-pole peak field $B_0$ (T) & 0.189 & 0.984\\
Maximum deflection angle $K/\gamma$ (\textmu rad) & 56.4 & 293.5\\
Transverse offset at the midpoint $x_\mathrm{mid}$ (\textmu m) & 1.15 & 6.00\\
Slippage $S$ & $0.2383\lambda_1$ & $1.7608\lambda_1$\\
\end{tabular}
\end{ruledtabular}
\end{minipage}
\end{table}

\begin{table}[!htb]
\caption{On-axis radiative couplings of the U and W segments (design Lorentz factor) and mean coupling for $N_\mathrm{unit}=14$; the sign is chosen so that $a_U$ is positive.}
\label{tab:coupling}
\centering\begin{minipage}{0.78\textwidth}
\begin{ruledtabular}
\begin{tabular}{lcccccccc}
$h$ & 1 & 2 & 3 & 4 & 5 & 6 & 7 & 8\\
\hline
$a_U$ & 0.172 & 0.312 & 0.396 & 0.413 & 0.370 & 0.287 & 0.188 & 0.100\\
$a_W$ & $-0.105$ & 0.181 & 0.384 & 0.422 & 0.316 & 0.149 & 0.019 & $-0.019$\\
$\bar a_h$ & 0.039 & 0.249 & 0.390 & 0.417 & 0.344 & 0.221 & 0.107 & 0.042\\
\end{tabular}
\end{ruledtabular}
\end{minipage}
\end{table}

\begin{figure}[!htb]
\centering
\includegraphics[width=178mm]{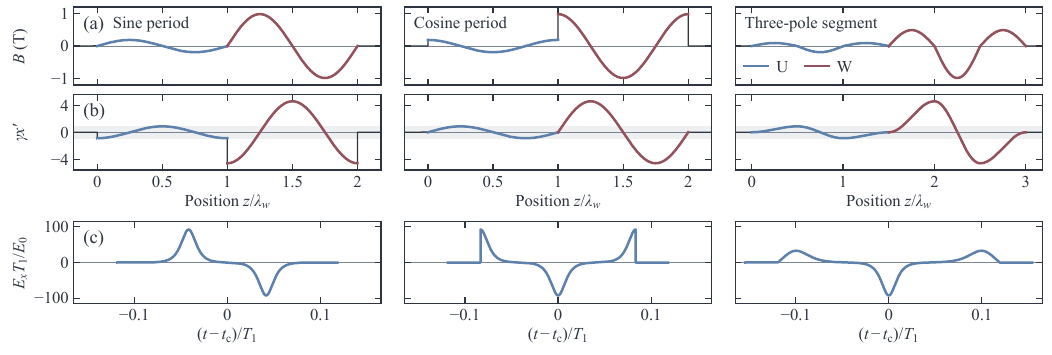}
\caption{Three single-period fields; each column shows a U segment (blue) followed by a W segment (red) ($K_U=0.8825$, $K_W=4.592$, $\lambda_w=5$~cm, $\gamma=15644.33$; the differences from Table~\ref{tab:segments} are not visible at this scale). Left, Puffin's built-in sine period, including the end kicks applied by the code; middle, the built-in cosine period, which deflects in $y$ (its W also has $K_W=4.592$, as in the other columns, whereas the whole-bunch cosine calculation of Sec.~\ref{sec:sim} uses $K_W=5.344$ to keep the phase matching); right, the three-pole segments. (a)~Magnetic field. (b)~Normalized deflection angle ($\gamma y'$ for the cosine period); light band, magnitude at most 1. (c)~Single-electron on-axis electric field of U.}
\label{fig:builtin}
\end{figure}

A single period cut from a conventional undulator is either a sine or a cosine period, and Puffin~\cite{Campbell2012} provides both as built-in options (Fig.~\ref{fig:builtin}). The orbit of one sine period does not close, and Puffin automatically compensates by applying abrupt changes in the deflection angle (end kicks) at the two ends of the segment. As a result, the on-axis field of U becomes a positive--negative double spike without the entrance and exit radiation. The orbit of one cosine period closes, but its field jumps at the two ends of the segment. The three-pole field rises and falls smoothly at both ends, closes the orbit within the segment, and is simple to build. We therefore adopt it in the main text.

\begin{figure}[!htb]
\centering
\includegraphics[width=178mm]{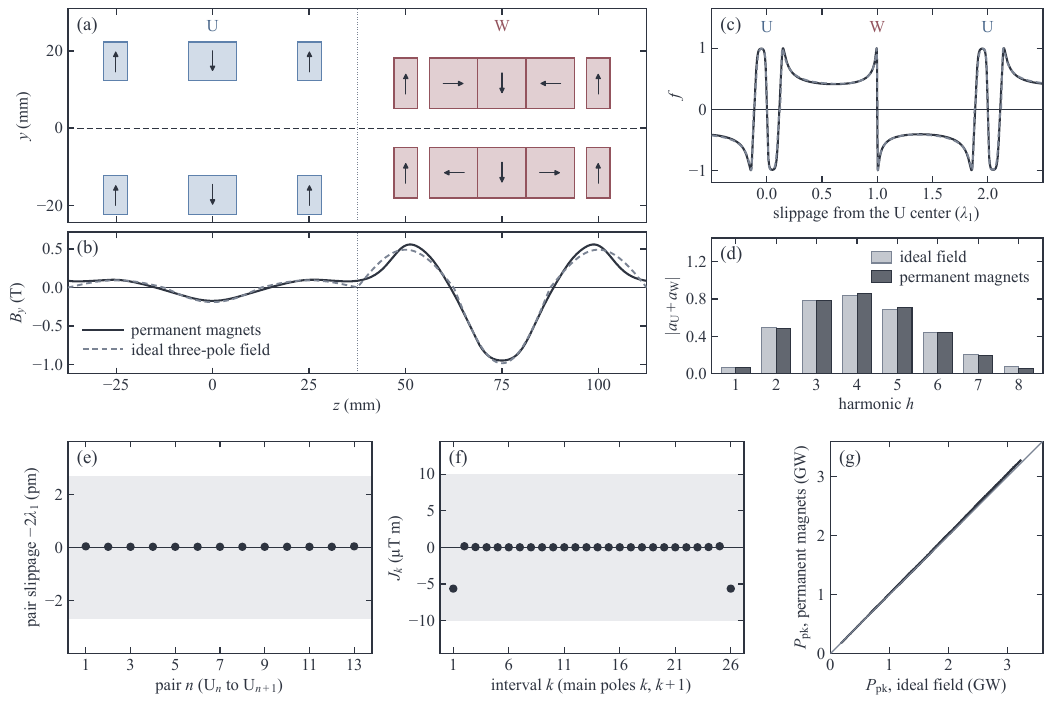}
\caption{Permanent-magnet structure and ideal three-pole field. (a)~Side view of the blocks of one U--W pair of modules; arrows, magnetization; dashed line, beam axis. (b)~On-axis magnetic field; dotted lines in (a) and (b), boundary between U and W. (c)~$f=2\gamma x'/(1+\gamma^2x'^2)$ versus slippage relative to the U center. In (b) and (c), solid lines show the permanent-magnet structure and dashed lines the ideal three-pole field (legend in (b)). (d)~Coupling per pair $|a_U+a_W|$, the sum of the on-axis radiative couplings of one U and one W at spectral line $h$. (e)~Slippage error of the 13 pairs of the entire array; light band, $\pm2.7$~pm. (f)~Field integral between adjacent main-pole centers along the array; light band, $\pm10$~\textmu T\,m. (g)~Pulse-by-pulse peak power from the coherent-summation model, permanent-magnet field map versus ideal field.}
\label{fig:pm}
\end{figure}

\begin{figure}[!htb]
\centering
\includegraphics[width=178mm]{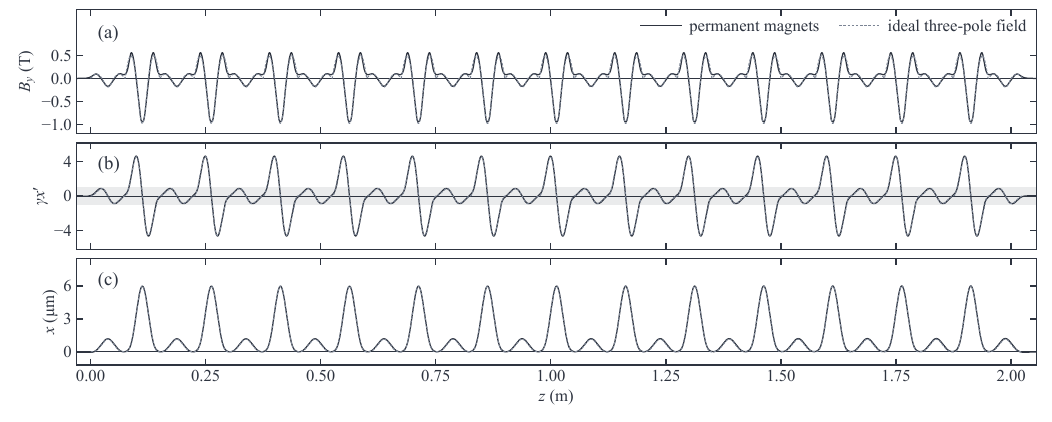}
\caption{Magnetic field and electron orbit along the entire alternating-period undulator (27 segments, $\mathrm{U}_1\mathrm{W}_1\cdots\mathrm{W}_{13}\mathrm{U}_{14}$, 2.025~m); solid lines, permanent-magnet structure (27 modules modeled as a single structure); dashed lines, ideal three-pole field. (a)~On-axis magnetic field. (b)~Normalized deflection angle of an electron entering on axis; light band, $|\gamma x'|\le1$. (c)~Transverse offset.}
\label{fig:array}
\end{figure}

This field can be realized with a pure permanent-magnet structure (no iron poles) with a 10-mm gap (Figs.~\ref{fig:pm} and \ref{fig:array}, Tables~\ref{tab:blocks} and \ref{tab:pm}). W is a Halbach-type three-pole structure. Each jaw of U consists of three vertically magnetized NdFeB blocks recessed from the gap surface, which weakens its field. We computed the field of the entire 27-module array as a single structure in the three-dimensional magnetostatics code Radia~\cite{ChubarRadia1998}, including the permeability of the material. The field closely matches the ideal profile [Fig.~\ref{fig:pm}(b)]. Each module's field is mirror symmetric about the main-pole center, and the field integral between adjacent main-pole centers is at most 0.17~\textmu T\,m except at the two ends of the array. Midpoint equivalence (Sec.~\ref{sec:segment}) therefore holds, and the modules can be joined end to end. Along the array the orbit closes segment by segment, and both the deflection angle and the offset return to zero at the exit (Fig.~\ref{fig:array}). The permanent-magnet U reproduces the ideal $K_U$, and the on-axis slippage of each pair is tuned to $2\lambda_1$. For the ideal field the on-axis slippage is $1.9991\lambda_1$, and it reaches $2\lambda_1$ only with the entrance angles of the beam; this difference of 0.8~pm per pair is well inside the limit of $\pm2.7$~pm. The slippage errors, field integrals, deflection angles, and demagnetizing field all lie within their limits [Figs.~\ref{fig:pm}(e) and \ref{fig:pm}(f), Table~\ref{tab:pm}]. In the coherent-summation model (Sec.~\ref{sec:model}), replacing the ideal field by the field map of the entire array changes the mean pulse energy, peak power, and full width at half maximum (FWHM) by $+1.5\%$, $+1.6\%$, and $+0.4\%$ [Fig.~\ref{fig:pm}(g)]. The design does not include clamping, shimming, or block sorting.

\begin{table}[!htb]
\caption{Magnet blocks of the permanent-magnet structure (10-mm gap, sintered NdFeB, $B_\mathrm{r}=1.26$~T). The sizes are width ($x$), height ($y$), and length along the beam ($z$); the U blocks are recessed by 7.32~mm from the gap surface. The array contains 214 blocks (1198~cm$^3$, 9.0~kg).}
\label{tab:blocks}
\begin{ruledtabular}
\begin{tabular}{llp{0.3\columnwidth}lcc}
Segment & Block & \raggedright Magnetization & Size (mm) & Per module & Whole array\\
\hline
U & main & \raggedright vertical & $50\times10\times12.5$ & 2 & 28\\
U & end & \raggedright vertical, opposite to the main block & $50\times10\times6.199$ & 4 & 56\\
W & main & \raggedright vertical & $50\times13.143\times12.5$ & 2 & 26\\
W & longitudinal & \raggedright longitudinal; upper-row blocks point toward the main block, lower-row blocks away from it & $50\times13.143\times12.5$ & 4 & 52\\
W & end & \raggedright vertical, opposite to the main block & $50\times13.143\times6.107$ & 4 & 52\\
\end{tabular}
\end{ruledtabular}
\end{table}

\begin{table}[!htb]
\caption{Field and radiation of the permanent-magnet structure. Values in parentheses are those of the ideal three-pole field or the required limits. For the permanent-magnet field, $K$ is taken as the largest $|\gamma x'|$ after the main pole (for the ideal field this is $K$). The coupling ratios and the demagnetizing field are calculated for one pair of modules, the other entries for the full 27-module array modeled as a single structure. The limit of $\pm2.7$~pm on the slippage of each pair corresponds to W peak fields matched to within $10^{-3}$; random segment-to-segment variations of this size lower the peak power by 1\% on average (Table~\ref{tab:tol}). The limit of $\pm1$~\textmu rad on the deflection angle is smaller than the rms divergence of the coherent third-harmonic radiation (2.6~\textmu rad, Sec.~\ref{sec:power}) and comparable to that of the eighth harmonic (1.2~\textmu rad). The field-integral limit of 10~\textmu T\,m deflects the electrons by 0.375~\textmu rad.}
\label{tab:pm}
\begin{ruledtabular}
\begin{tabular}{p{0.27\columnwidth}p{0.69\columnwidth}}
\raggedright Main-pole field of U and W & 0.173 and 0.948~T (0.189 and 0.984~T)\\
\raggedright $K_U$, $K_W$ & 0.8826, 4.665 (0.8826, 4.592)\\
\raggedright Slippage of each pair minus $2\lambda_1$ & below 1~pm ($\pm2.7$~pm)\\
\raggedright Field integral $J_k$ between main-pole centers & $-5.6$~\textmu T\,m at the two ends, at most 0.17~\textmu T\,m elsewhere ($\pm10$)\\
\raggedright Deflection angle at the main-pole centers & $\le0.21$~\textmu rad ($\pm1$)\\
\raggedright Coupling ratio per pair (permanent-magnet/ideal) & $h=1$, 1.046; $h=2$--6, 0.983--1.029; $h=7$ and 8, 0.940 and 0.699 (1)\\
\raggedright Strongest demagnetizing field $\mu_0H$ & $-0.81$~T (common grades $\mu_0H_\mathrm{cJ}\ge2.0$~T)\\
\end{tabular}
\end{ruledtabular}
\end{table}

%% file: sm_s3.tex
\section{Upstream FEL and entrance beam}
\label{sec:beam}

\begin{figure}[!htb]
\centering
\includegraphics[width=178mm]{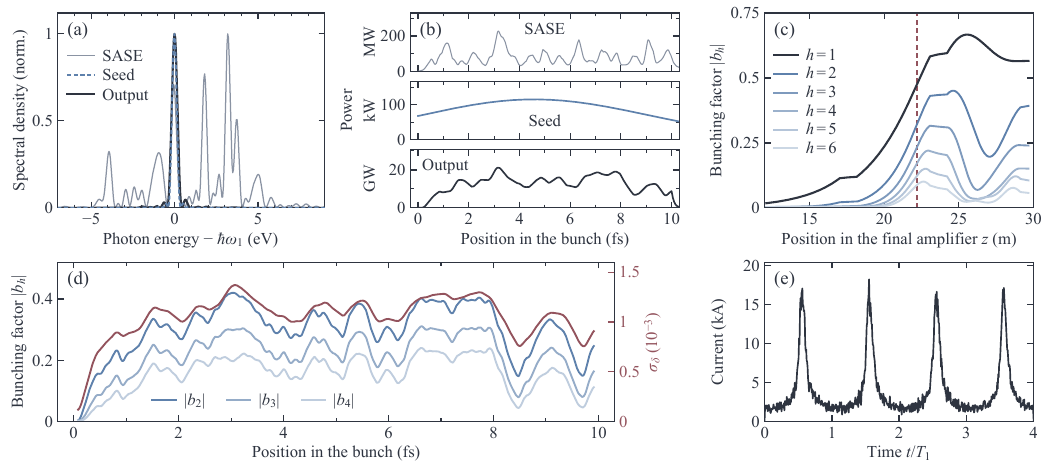}
\caption{Three-dimensional simulation of the upstream FEL. (a)~Normalized on-axis far-field spectra of the SASE radiation at the exit of the first stage, of the seed filtered by the monochromator, and of the output at the extraction point. (b)~Corresponding power profiles along the bunch (bunch head at right). (c)~Mean bunching factors of the harmonics $h=1$--6 in the final amplifier; dashed line, extraction point. (d)~$|b_2|$, $|b_3|$, $|b_4|$, and relative slice energy spread (right axis) along the bunch at the extraction point. (e)~Current of four periods in the middle of the bunch at the entrance of the alternating-period undulator.}
\label{fig:upstream}
\end{figure}

The alternating-period undulator receives the microbunches already formed in the upstream FEL. We simulated the upstream FEL with Genesis~1.3, version~4~\cite{Reiche1999,Reiche2024}, in three dimensions and in time-dependent mode. An 8.0-GeV, 4.0-kA, 10-fs electron beam drives a single-stage self-seeded FEL~\cite{Feldhaus1997,Ratner2015}. Extracted before peak fundamental bunching, at $z=22.22$~m in the final amplifier ($z$ measured from the entrance of the final amplifier), the beam passes through a 1.1-m extraction line with matching quadrupoles into the alternating-period undulator (Table~\ref{tab:beam}, Fig.~\ref{fig:upstream}). Because each output pulse sums the radiation of $N_\mathrm{s}$ consecutive microbunches, the bunching phase must be continuous along the bunch. In the simulated beam, the rms jump of the fundamental bunching phase between adjacent periods is 0.010~rad. The slow variation of the slice mean energy ($\pm2.4\times10^{-4}$), acting through the dispersion accumulated from the extraction point to the middle of the alternating-period undulator ($R_{56}=26.8$~nm), causes the fundamental phase to drift by $\pm0.05$~rad and the phase of harmonic $h$ to drift $h$ times as much. Slice-to-slice variations in saturation depth at the extraction point [Fig.~\ref{fig:upstream}(d)] shape the pulses along the bunch (Sec.~\ref{sec:train}).

\begin{table}[!htb]
\caption{Parameters of the upstream FEL, the extraction line, and the beam at the entrance of the alternating-period undulator. The bunch body consists of the 2993 periods of the flat-top current that remain after removing 10\% at the tail and 5\% at the head. The entrance bunching factors are quadratic means, $\langle|b_h|^2\rangle^{1/2}$, over the periods of the bunch body, the values used for $I_0|b_h|$ in Table~\ref{tab:power}; $|b_6|$--$|b_8|$ are corrected for the noise due to the finite number of simulation particles. Values after $\pm$ are rms variations (standard deviations) over the periods.}
\label{tab:beam}
\begin{ruledtabular}
\begin{tabular}{p{0.27\columnwidth}p{0.69\columnwidth}}
\multicolumn{2}{l}{\emph{Electron beam (FEL entrance)}}\\
\raggedright Energy & 8.0~GeV ($\gamma_0=15655.6$)\\
\raggedright Current, length, charge & 4.0-kA flat top, 10.0~fs, 40~pC\\
\raggedright Normalized emittance & 0.40~\textmu m\\
\raggedright Relative slice energy spread & $1.0\times10^{-4}$\\
\hline
\multicolumn{2}{l}{\emph{Upstream single-stage self-seeded FEL}}\\
\raggedright Undulator & planar, $\lambda_u=3.9$~cm, $K=4.401$, 127 periods per module\\
\raggedright First stage (self-amplified spontaneous emission, SASE) & 18.16~m, mean output power 84~MW\\
\raggedright Chicane and monochromator & electron delay 200~\textmu m; resolving power 7500, peak efficiency 4\%, mean seed power 99~kW\\
\raggedright Final amplifier ($z$ from its entrance) & saturation at 27.7~m with 48~GW; extraction at 22.22~m with 14.0~GW, spectral FWHM 0.39~eV\\
\raggedright One-dimensional Pierce parameter & $\rho=1.8\times10^{-3}$\\
\hline
\multicolumn{2}{l}{\emph{Entrance of the alternating-period undulator (after the 1.1-m extraction line)}}\\
\raggedright Microbunch period & $\lambda_1=0.8515$~nm, $T_1=2.840$~as, $\hbar\omega_1=1456.0$~eV\\
\raggedright Mean Lorentz factor of the bunch body & 15644.9\\
\raggedright Relative slice energy spread & $(1.12\pm0.13)\times10^{-3}$\\
\raggedright Current-spike FWHM & $363\pm63$~zs\\
\raggedright $|b_1|$--$|b_8|$ & 0.491, 0.339, 0.248, 0.182, 0.131, 0.091, 0.062, 0.041\\
\end{tabular}
\end{ruledtabular}
\end{table}

%% file: sm_s4.tex
\section{Three-dimensional simulation}
\label{sec:sim}

The three-dimensional (3D) simulations use the unaveraged code Puffin~\cite{Campbell2012}, which integrates the electron motion in the magnetic field directly and resolves the radiation process within a single undulator period. In the code we replaced the built-in sine and cosine periods by the three-pole field of Eq.~(\ref{eq:field}) (Sec.~\ref{sec:pm}) and removed Puffin's own end kicks; the electron orbits and the slippage follow from step-by-step integration in this field, and the rest of the code is unchanged. The simulations use only the on-axis field $B_y(z)$ of Eq.~(\ref{eq:field}) and therefore omit the natural focusing of the undulator; the natural-focusing length of W is 54~m, much longer than the alternating-period undulator. The three-pole patch for Puffin and the coherent-summation model (Sec.~\ref{sec:model}) are available at \url{https://github.com/Jinko12/model}, and the input files of all calculations are released with the Letter. Table~\ref{tab:checks} lists the checks of the simulations.

After each segment the radiation is recorded on an observation screen a distance $L_\mathrm{s}=50$~m downstream of the entrance, covering $\pm1.5$~mm ($\pm30$~\textmu rad, much larger than the coherent cones of all harmonics) and photon energies from 250~eV to 12.25~keV. The screen field is converted to the analytic signal $A(\bm X,t)=-i\sum_\omega\tilde E(\bm X,\omega)e^{-i\omega t}$ ($-i$ is the far-field Fresnel factor), and $P(t)\propto\sum_{\bm X}|A(\bm X,t)|^2$ is the envelope power integrated over the screen. A macroparticle representing $w$ electrons radiates $w^2$ times the single-electron intensity, whereas $w$ real electrons with uncorrelated phases radiate $w$ times as much; this excess incoherent radiation is subtracted from $P(t)$. At each screen point the time is first corrected for the paraxial path delay from the center of the alternating-period undulator, $|\bm X|^2/[2c(L_\mathrm{s}-L_\mathrm{AB}/2)]$, where $L_\mathrm{AB}$ is the total length of the recorded segments, so that time is referred to a sphere centered there. Centering the sphere at the entrance or the exit instead changes the peak power by at most 1.1\% in the three slots checked.

The power $P(t)$ is divided into time slots of one microbunch period $T_1$, and within each slot the pulse energy, peak power, and pulse width are defined as the integral, maximum, and FWHM of $P(t)$. A pulse is valid when the $N_\mathrm{s}$ periods it collects all lie within the bunch and its energy exceeds one tenth of the median. The statistics are means $\pm$ rms variations over the valid pulses and cover all radiation in the recorded band, including the fundamental emitted in the alternating-period undulator itself. The spectral centroid is the energy-weighted mean photon energy of the lines of the harmonic comb, and $T_\mathrm{c}$ is the corresponding optical cycle. To compare waveforms, the on-axis electric field of each pulse is aligned at its power-peak time and normalized to its own on-axis envelope peak; the waveform deviation is the rms difference between this field and the mean waveform within $\pm T_\mathrm{c}/2$, in units of the peak of the mean waveform. Averaged over all pulses at the exit, it is 6.8\%. The interpulse background is the ratio of the minimum of $P(t)$ between two adjacent pulses to the mean of their peaks. After a single U it is $(6.8\pm1.8)\%$, of which about 2 percentage points are numerical noise of the simulation (Sec.~\ref{sec:train}), leaving about 5\%; at the exit it is $(1.3\pm0.4)\%$.

\begin{figure}[!htb]
\begin{minipage}[t]{86mm}
\centering
\includegraphics[width=86mm]{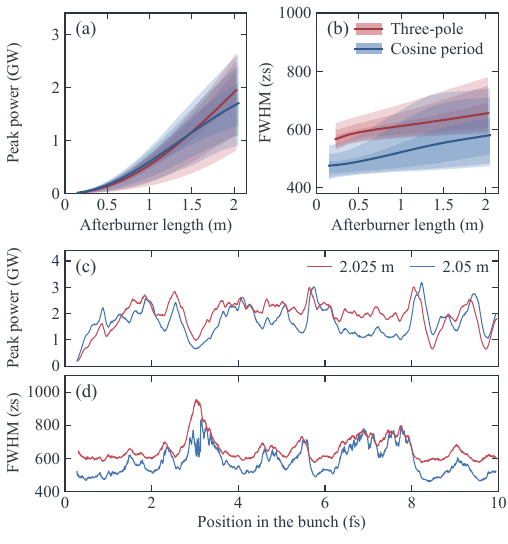}
\caption{Whole-bunch calculations with the three-pole segments of the modified Puffin (red) and with the built-in cosine period of the unmodified Puffin (blue). (a)~Peak power and (b)~FWHM versus the length of the alternating-period undulator (afterburner); bands from light to dark contain 90\%, 80\%, and 50\% of the pulses, and solid lines are means. (c)~Peak power and (d)~FWHM along the bunch (undulator length 2.025~m with three-pole segments and 2.05~m with cosine periods; bunch head at right).}
\label{fig:cos}
\end{minipage}\hfill
\begin{minipage}[t]{86mm}
\centering
\includegraphics[width=86mm]{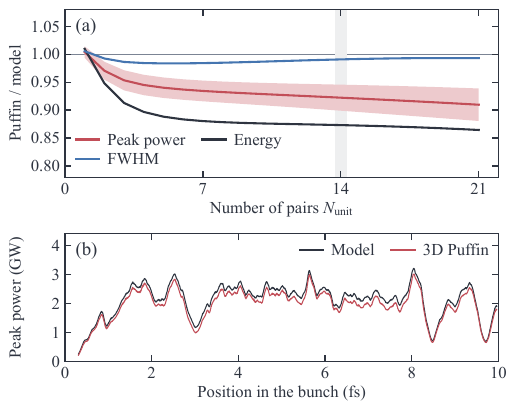}
\caption{Comparison of the 3D Puffin simulation with the coherent-summation model. (a)~Ratios of the means (Puffin/model) versus $N_\mathrm{unit}$; the half-width of the light band is the rms of the pulse-by-pulse peak-power ratio, and the gray vertical band marks $N_\mathrm{unit}=14$ (27 segments). (b)~Peak power along the bunch at $N_\mathrm{unit}=14$.}
\label{fig:model}
\end{minipage}
\end{figure}

The orbit of Puffin's built-in cosine period is continuous and closes within the segment, although its field jumps at the two ends (Sec.~\ref{sec:pm}). Apart from this unphysical feature, the unmodified code can also model the in-phase addition from segment to segment. With one cosine period per segment ($\lambda_w=5$~cm, the same $K_U$, and $K_W=5.344$ so that the slippage per pair is $2\lambda_1$), a whole-bunch calculation with the same beam reproduces this addition, the nearly quadratic growth of the peak power, and the variation along the bunch (Fig.~\ref{fig:cos}, Table~\ref{tab:cos}). For 27 segments in both cases, the pulse-by-pulse correlation coefficients between the two calculations are 0.94 for peak power and 0.98 for FWHM. The cosine-period pulses are weaker. In that lattice, U is one full 5-cm period with slippage $S_U=\lambda_1/6$, smaller than the $0.238\lambda_1$ of the 7.5-cm three-pole segment, and the coupling per pair calculated from the single-electron field is smaller at the second to fourth harmonics, which carry most of the pulse energy. This coupling predicts a cosine-to-three-pole pulse-energy ratio of 0.40 at 27 segments, compared with 0.42 from Puffin.

\begin{table}[!htb]
\caption{Checks of the 3D simulation and of the coherent-summation model.}
\label{tab:checks}
\begin{ruledtabular}
\begin{tabular}{p{0.27\columnwidth}p{0.69\columnwidth}}
\raggedright Three segments $\mathrm{U}_1\mathrm{W}_1\mathrm{U}_2$, Puffin & the exit deflection angle of each segment returns to its entrance value (to within $2\times10^{-6}K/\gamma$); $S_U+S_W=2.0001\lambda_1$; the $\mathrm{U}_1$ pulse has advanced by $1.001\lambda_1$ and $2.003\lambda_1$ at the midpoints of $\mathrm{W}_1$ and $\mathrm{U}_2$; W-to-U pulse field-amplitude ratio 0.68 (0.679 from the single-electron field of Eq.~(2) of the main text), phase difference 0.03~rad; peak-power ratio at the exits of the three segments $1:2.82:7.36$ ($1:2.82:7.39$ for in-phase addition with the field amplitudes of the three segments)\\
\raggedright Finer transverse grid (part of the bunch, 34--58 pulses, 3--27 segments) & mean pulse energy, peak power, and FWHM change by at most 1.0\%, pulse by pulse by at most 1.5\% (pulse by pulse at most 0.07\% at 27 segments)\\
\raggedright A pulse depends only on the electrons it slips over & the same pulse computed in two calculations that include different electrons outside the periods it slips over; rms differences of energy, peak power, and FWHM at most 1.6\% at 1, 3, and 9 segments and 0.04\%--0.14\% at 27 segments; mean differences at most 0.04\%\\
\raggedright Single-electron field of the model versus the Li\'enard--Wiechert integral~\cite{Chubar1998}, 43 segments, $h=1$--12 (covering the 27 segments and $h=1$--8 used) & amplitudes within 1.4\%, phases within 0.033~rad\\
\raggedright Line sum versus continuous spectrum, 34 pulses at the bunch center, 27 segments & energy, peak power, and FWHM differ by at most 0.90\%, 0.64\%, and 0.72\%\\
\raggedright Puffin/model & ratios of the means of energy, peak power, and FWHM 1.0095, 1.0038, and 1.0053 after a single U (rms of the pulse-by-pulse ratios 1.2\%, 1.0\%, and 1.2\%) and 0.873, 0.922, and 0.991 at 27 segments\\
\end{tabular}
\end{ruledtabular}
\end{table}

\begin{table}[!htb]
\caption{Whole-bunch results of the modified Puffin (three-pole segments) and the unmodified Puffin (built-in cosine period) for the same beam (mean $\pm$ rms variation along the bunch).}
\label{tab:cos}
\centering\begin{minipage}{0.86\textwidth}
\begin{ruledtabular}
\begin{tabular}{lccccc}
Type & Segments & Length (m) & Pulse energy (nJ) & Peak power (GW) & FWHM (zs)\\
\hline
Three-pole & 27 & 2.025 & $1.42\pm0.38$ & $1.95\pm0.53$ & $656\pm71$\\
Cosine period & 27 & 1.350 & $0.60\pm0.16$ & $0.98\pm0.30$ & $546\pm86$\\
Cosine period & 41 & 2.050 & $1.10\pm0.27$ & $1.70\pm0.53$ & $581\pm84$\\
\end{tabular}
\end{ruledtabular}
\end{minipage}
\end{table}

%% file: sm_s5.tex
\section{Coherent-summation model}
\label{sec:model}

In the alternating-period undulator, the energy an electron exchanges with the radiation is of order $10^{-5}$ of its total energy. Through the dispersion of 27 segments ($R_{56}\approx45$~nm), this energy change shifts the electron longitudinally by less than 0.5~pm, far below $\lambda_8/(2\pi)=17$~pm of the eighth harmonic. The electron motion is therefore unaffected by the radiation, there is no FEL gain in the alternating-period undulator, and the output field is the linear superposition of the fields radiated by every electron in every segment. An electron crossing a segment emits a single short waveform of a few spikes (Sec.~\ref{sec:segment}). This waveform is fixed by the field of the segment and is the same for all electrons, which differ only in their arrival times and transverse positions at the segment. We can thus split the calculation into two steps, computing the radiation of one reference electron per segment once from its exact orbit and then including the arrival time and transverse position of every electron as phase factors summed over all electrons.

The reference electron enters the alternating-period undulator on axis with the Lorentz factor $\gamma_\mathrm{ref}$ (the mean over 60 periods at the middle of the bunch, 15644.35). Crossing segment $k$ alone (entrance $z_{0,k}$, midpoint $z_{\mathrm{c},k}$), it produces at the transverse position $\bm X$ on the observation screen, a distance $L_\mathrm{s}$ downstream of the entrance, the field
\begin{equation}
\bm F_{1,k}(\bm X,\omega)=E_{0,k}\!\int\! e^{i\omega t_\mathrm{obs}(z)}\,\mathrm{d}\bm f,\qquad
\bm f=\frac{2\bm u}{1+|\bm u|^2},\qquad
\bm u=\gamma_\mathrm{ref}\Big(\bm\beta_\perp-\frac{\bm X}{L_\mathrm{s}-z_{\mathrm{c},k}}\Big),
\label{eq:F1}
\end{equation}
\begin{equation}
ct_\mathrm{obs}(z)-L_\mathrm{s}=\int_0^z\frac{1+\gamma_\mathrm{ref}^2x'^2}{2\gamma_\mathrm{ref}^2}\mathrm{d}z'+\frac{|\bm X-x(z)\hat{\bm x}|^2}{2(L_\mathrm{s}-z)},
\label{eq:tobs}
\end{equation}
with $E_{0,k}=e\gamma_\mathrm{ref}/[4\pi\varepsilon_0c(L_\mathrm{s}-z_{\mathrm{c},k})]$. Here $\bm u$ is the difference between the electron velocity direction and the observation direction (in units of $1/\gamma$), $\bm f$ generalizes $f$ of Sec.~\ref{sec:segment} to off-axis observation points, and $t_\mathrm{obs}(z)$ is the arrival time at $\bm X$ of the radiation emitted at $z$. The first term on the right-hand side of Eq.~(\ref{eq:tobs}) is the distance by which the electron lags the light on reaching $z$ (including the straight flight before the segment), and the second term is the extra paraxial path length from the source to $\bm X$. For $\bm X=0$, Eq.~(\ref{eq:F1}) is the spectrum of Eq.~(2) of the main text.

Electron $j$ arrives at the entrance at time $t_j$ with transverse position $\bm r_j$, angle $\bm r'_j$, and Lorentz factor $\gamma_j$. Its radiation in segment $k$ is that of the reference electron, delayed by $t_j+\Delta_{j,k}$ and emitted from a source shifted transversely by $\bm r_{j,k}=\bm r_j+\bm r'_jz_{\mathrm{c},k}$,
\begin{equation}
\bm E_{j,k}\simeq e^{i\omega(t_j+\Delta_{j,k})}e^{i\psi_{j,k}}\bm F_{1,k},
\label{eq:single}
\end{equation}
\begin{equation}
\Delta_{j,k}=\frac{1}{c}\Big[S^{(0)}_k\frac{\gamma_\mathrm{ref}^2}{\gamma_j^2}+\frac{|\bm r'_j|^2z_{0,k}}{2}-\frac{z_{0,k}}{2\gamma_\mathrm{ref}^2}\Big],\qquad
\psi_{j,k}=\frac{\omega}{2c}\,\frac{|\bm r_{j,k}|^2-2\bm X\cdot\bm r_{j,k}}{L_\mathrm{s}-z_{\mathrm{c},k}}.
\label{eq:delay}
\end{equation}
Here $\Delta_{j,k}$ is the delay of electron $j$ on reaching segment $k$ relative to the reference electron of Eq.~(\ref{eq:F1}), which crosses segment $k$ alone after a straight flight. In the first term, $S^{(0)}_k$ is the slippage of an on-axis electron with $\gamma_\mathrm{ref}$ from the entrance of the alternating-period undulator to the entrance of segment $k$; the second term is the extra path length of an electron entering at the angle $\bm r'_j$, and the third subtracts the straight-flight slippage already contained in $\bm F_{1,k}$. The phase $\psi_{j,k}$ is due to the path difference between the shifted source and $\bm X$ on the screen. A lower-energy electron moves more slowly, and in the first term its slippage grows as $(\gamma_\mathrm{ref}/\gamma_j)^2$, so a relative energy deviation $\delta_j$ changes its slippage up to segment $k$ by $-2\delta_jS^{(0)}_k$, which is the intrinsic dispersion of the segments acting on the microbunches. In the model the microbunches are thus compressed or stretched segment by segment along the alternating-period undulator, and the higher harmonics debunch (Secs.~\ref{sec:power} and \ref{sec:width}), without any FEL interaction between the electrons.

The bunch is divided into fundamental periods of length $T_1$, each containing one microbunch. When the light of time slot $s$ on the screen reaches the midpoint of segment $k$, it is ahead of the electrons by $r_k=\mathrm{round}[(S^{(0)}_k+S_k/2)/\lambda_1]$ periods ($r_k=0$ for $\mathrm{U}_1$, 1 for $\mathrm{W}_1$, 2 for $\mathrm{U}_2$, and so on), and in that segment it receives the radiation of the electrons in period $s+r_k$. A slot therefore collects in sequence the midpoint radiation of $N_\mathrm{s}$ consecutive microbunches; this is the in-phase addition from segment to segment shown in Figs.~1(b) and 2(c) of the main text. Because the current is nearly periodic in $T_1$, the field within each slot can be written as a Fourier series in the harmonics $h\omega_1$, and the complex amplitude of harmonic $h$ in slot $s$ is
\begin{equation}
\bm{\mathcal A}_h(s,\bm X)=\sum_k\bm F_{1,k}(\bm X,h\omega_1)\!\!\sum_{j\in\mathcal P(s+r_k)}\!\!e^{ih\omega_1(t_j+\Delta_{j,k})}e^{i\psi_{j,k}},
\label{eq:slot}
\end{equation}
where $\mathcal P(n)$ is the set of electrons in period $n$. The Fourier description requires the amplitudes to vary slowly from period to period, which holds except at the two ends of the bunch. The envelope power within a slot is the coherent sum of these harmonics,
\begin{equation*}
P_s(t)\propto\sum_{\bm X}\Big|\sum_h\bm{\mathcal A}_h(s,\bm X)\,e^{-ih\omega_1t}\Big|^2,
\end{equation*}
defined in the same way as $P(t)$ in Sec.~\ref{sec:sim}.

The model uses one single-electron waveform per segment and takes the electron energies and angles as constant within the alternating-period undulator. Shifting the source transversely moves the angular distribution by less than 1~\textmu rad, far below the single-electron cone $1/\gamma=64$~\textmu rad. An energy deviation changes the deflection angle and the field amplitude within a segment at the $10^{-3}$ level, and the corresponding change in the slippage within a segment amounts to a phase of about 0.1~rad at $h=8$ and $\delta=\sigma_\delta$. The model shifts the source of an electron entering at an angle but, unlike Puffin, does not rotate its single-electron radiation pattern with the angle. This rotation is appreciable for W, whose orbit is offset from the axis by 6~\textmu m at its midpoint, so that the phase of its radiation pattern varies over an angular scale $1/(k_hx_\mathrm{mid})$, with $k_h=h\omega_1/c$ (7.5~\textmu rad at $h=3$ and 2.8~\textmu rad at $h=8$), comparable to the rms beam divergence of 2.3~\textmu rad. In five slots checked at the exit, including the rotation lowers the pulse energy by 0.5\%--1.2\% and the peak power by 0.9\%--2.7\% and broadens the FWHM by 0.6\%--2.0\%.

Neither Puffin nor the model includes longitudinal space charge or incoherent synchrotron radiation. An estimate based on the entrance beam shows that longitudinal space charge in the extraction line and the alternating-period undulator changes the electron energies by $(2$--$4)\times10^{-5}$, slightly lengthens the microbunches, and lowers the exit peak power by 1.5\%--3\% (by 0.1\%--0.2\% after a single U). Incoherent synchrotron radiation removes on average $2.5\times10^{-6}$ of the electron energy and adds $3\times10^{-6}$ to the energy spread, both far below $\sigma_\delta$.

The calculations use the lines $h=1$--8 and sum over the whole bunch. Table~\ref{tab:checks} lists the checks of the model, which compare the single-electron field with the exact Li\'enard--Wiechert integral, the line sum with the continuous spectrum, and the model pulses with those of the whole-bunch Puffin simulation. Figure~\ref{fig:model} shows the ratios and the peak power of the pulses along the bunch.

At the exit, the pulse energy and peak power from Puffin are 13\% and 8\% below those of the model (ratios of the means, Table~\ref{tab:checks}), and the FWHM differs by less than 1\%. Puffin's paraxial wave equation takes only the transverse current as its source and omits the charge-density-gradient term. The term of the single-electron far field proportional to the observation angle [the second term of $\bm u$ in Eq.~(\ref{eq:F1})] arises from the charge-density gradient, so on-axis radiation is unaffected, whereas off-axis radiation is not reproduced correctly. The on-axis couplings of U and W at the fundamental nearly cancel because of their opposite signs (Table~\ref{tab:coupling}), and the fundamental radiation is mostly off axis (Sec.~\ref{sec:power}). We therefore attribute the weak fundamental in Puffin, a deficit in the off-axis fundamental radiation of W, to the omitted term. After a single U the fundamental line carries 16\% of the comb energy in Puffin and 14\% in the model; at the exit its share drops to 4\% in Puffin but remains 14\% in the model, and per pulse the fundamental line carries 59.6~pJ in Puffin and 221~pJ in the model.

In a separate configuration of 17 segments that likewise alternated low-$K$ and high-$K$ single-period segments, a particle-by-particle calculation with the Synchrotron Radiation Workshop code (SRW)~\cite{Chubar1998} agreed with the model to within 2\% at 0.75--1.3~keV, whereas Puffin gave only 0.28 times the model value. Replacing the fundamental of Puffin by that of the model removes about three quarters of the energy difference and about half of the peak-power difference; the rest arises from differences between the two calculations at the higher harmonics, part of which is the rotation of the radiation pattern omitted in the model. The statistics in the main text and in this Supplemental Material are not corrected for these differences.

%% file: sm_s6.tex
\section{Pulse train: distribution, SASE, and phase locking}
\label{sec:train}

\begin{figure}[!htb]
\begin{minipage}[t]{86mm}
\centering
\vspace{0pt}
\includegraphics[width=86mm]{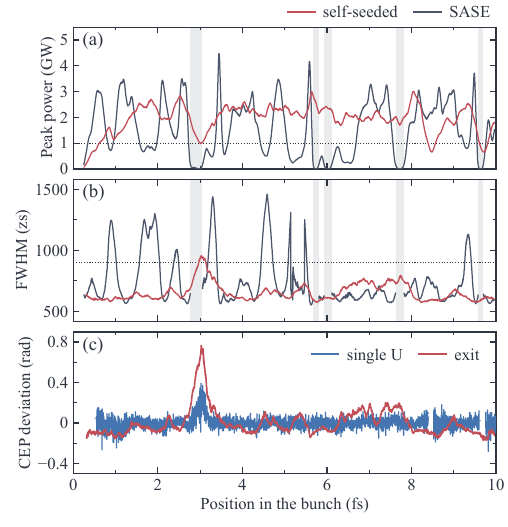}
\caption{Pulses along the bunch, bunch head at right. (a)~Peak power and (b)~FWHM at the exit (27 segments); red, self-seeded beam; dark gray-blue, SASE beam; light bands, intervals without valid SASE pulses (energy below one tenth of the median); dotted lines, the 1-GW and 900-zs thresholds of the main text. (c)~Deviation of the CEP from its mean; blue, after a single U (gaps without valid pulses); red, exit.}
\label{fig:train}
\end{minipage}\hfill
\begin{minipage}[t]{86mm}
\vspace{0pt}
\captype{table}
\caption{Whole-bunch results at the exit of the alternating-period undulator (27 segments) for the self-seeded and SASE beams, and period-by-period bunching factors and relative slice energy spread of the bunch body at the entrance. The fraction of valid pulses refers to the 3420 flat-top slots; the other entries are means $\pm$ rms variations (at the exit over valid pulses, at the entrance over periods).}
\label{tab:sase}
\begin{ruledtabular}
\begin{tabular}{lcc}
 & Self-seeded & SASE\\
\hline
Fraction of valid pulses & 99.4\% & 90.4\%\\
Pulse energy (nJ) & $1.42\pm0.38$ & $1.33\pm0.65$\\
Peak power (GW) & $1.95\pm0.53$ & $1.73\pm0.99$\\
FWHM (zs) & $656\pm71$ & $744\pm204$\\
Entrance $|b_2|$ & $0.334\pm0.059$ & $0.328\pm0.140$\\
Entrance $|b_3|$ & $0.243\pm0.052$ & $0.234\pm0.112$\\
Entrance $|b_4|$ & $0.177\pm0.042$ & $0.164\pm0.088$\\
Entrance $\sigma_\delta$ ($10^{-3}$) & $1.12\pm0.13$ & $1.04\pm0.33$\\
\end{tabular}
\end{ruledtabular}
\end{minipage}
\end{figure}

At the exit (27 segments) the pulses vary slowly along the bunch [Figs.~\ref{fig:train}(a) and \ref{fig:train}(b); positions along the bunch are measured from the tail] because the saturation depth differs from slice to slice at the extraction point [Fig.~\ref{fig:upstream}(d)]. In more deeply saturated slices the energy spread is larger and the higher harmonics debunch faster (Sec.~\ref{sec:width}). The pulses near 3~fs, where saturation is deepest, are the widest (956~zs), and the peak power dips there to 0.98~GW. Where the entrance bunching is low, the single-U pulse energy can fall below one tenth of the median, the energy threshold of Sec.~\ref{sec:sim}. Of the 3398 valid pulses at the exit, 190 lie in three such regions (0.31--0.59, 8.44--8.56, and 9.64--9.79~fs, mean $|b_2|$ of 0.15, compared with 0.33 in the bunch body) and fall below this threshold after a single U, where 3234 pulses are valid. Another 26 pulses are valid only after a single U.

For the SASE case the same upstream FEL is simulated with self-seeding switched off. The beam is extracted where its mean bunching is close to that of the self-seeded beam ($z=34.32$~m from the FEL entrance, with the self-seeding chicane replaced by a drift) and is sent through the same alternating-period undulator and analyzed in the same way (Table~\ref{tab:sase}). Averaged over valid pulses, its pulse energy and peak power are 94\% and 89\% of those of the self-seeded beam; averaged over all flat-top slots (the 3420 slots that collect radiation only from periods of the flat-top current and lie beyond 0.25~fs), they are 86\% and 81\%. Each pulse is radiated only by the electrons in the 27 periods it slips over. This span is shorter than the coherence length of the SASE bunching at the first to fifth harmonics (140, 70, 50, 39, and 31 periods) and comparable to that at the sixth (25 periods), so the pulse train resolves the SASE spikes one by one. Pulses are stronger at the spikes and nearly absent between them, where the harmonic bunching nearly vanishes [light bands in Fig.~\ref{fig:train}(a), 9.6\% of the slots]; these empty slots lower the averages over all slots.

The carrier-envelope phase (CEP) is the phase of $A(0,t)$ (Sec.~\ref{sec:sim}) at the on-axis envelope peak. The on-axis spectral amplitudes of a single electron are real at all harmonics apart from the common factor $e^{i\omega t_{\mathrm{c},k}}$ [Eq.~(\ref{eq:midpoint})], and the harmonics of a microbunch are in phase at the current spike, so the carrier phase is locked to the envelope peak [Fig.~\ref{fig:train}(c)]. Fluctuations of the microbunch arrival time (rms 74~zs after a single U) shift carrier and envelope together and are uncorrelated with the CEP (correlation coefficient $-0.01$). After a single U, the rms CEP variation along the bunch is 0.06~rad. The mean CEP difference between adjacent pulses is zero ($-0.0001$~rad after a single U and $0.0000$~rad at the exit, with standard errors of 0.0012 and 0.0002~rad), i.e., the carrier-envelope offset frequency of the frequency comb is zero. Along the undulator, dispersion changes the amplitude and the phase of the bunching at each harmonic (Sec.~\ref{sec:width}). The part of the phase change that is proportional to the harmonic order only delays the pulse; the remaining part shifts the carrier relative to the envelope and accumulates toward the exit. At the exit, the rms CEP difference between adjacent pulses is 0.014~rad, and the rms variation along the bunch grows to 0.14~rad, dominated by the most deeply saturated region near 3~fs; elsewhere it is 0.08~rad.

At the exit the lines $h=1$--6 of the harmonic comb have widths of 0.391--0.406~eV, close to the flat-top transform limit of 0.380~eV for 3398 valid pulses. The spectral centroid of the comb is 4.10~keV after a single U and 4.42~keV at the exit. After a single U, incoherent broadband radiation between the lines carries an additional 19\% of the energy (centroid 6.6~keV). One electron crossing U radiates 10.5~eV onto the observation screen, and the shot noise of the $7.1\times10^4$ electrons per period amounts to 0.12~pJ. The simulated broadband energy, 0.66~pJ per period, exceeds this level because the macroparticles used in the FEL simulation are correlated. The subtraction of Sec.~\ref{sec:sim} assumes independent macroparticles and does not remove this excess, which is the same in Puffin and in the model. This numerical noise inflates the single-U pulse energy by about 15\% and also raises the peak power and the interpulse background. From the distribution of the electrons over a period, we estimate that about 2 percentage points of the background are due to this noise. At the exit the broadband part is only 0.2\%.

%% file: sm_s7.tex
\section{Spectral-line power and peak power}
\label{sec:power}

A single electron crossing segment $k$ produces the on-axis field $E_x=E_0\,\mathrm{d}f/\mathrm{d}t$, whose spectrum $\tilde E_k(\omega)$ is given by Eq.~(\ref{eq:midpoint}). The far-field energy flux is $E_x^2/Z_0$, and by Parseval's theorem the energy radiated by this electron per unit solid angle and unit frequency is $r^2|\tilde E_k|^2/(\pi Z_0)$, i.e.,
\begin{equation}
\frac{\mathrm{d}^2W_\mathrm{e}}{\mathrm{d}\omega\,\mathrm{d}\Omega}=\frac{\alpha\hbar\gamma^2}{4\pi^2}\Big|\int e^{i\omega t}\,\mathrm{d}f\Big|^2=\frac{\alpha\hbar\gamma^2h^2}{\pi^2}\,a_k^2(h),
\label{eq:single1}
\end{equation}
where $\alpha$ is the fine-structure constant.

The microbunch in each fundamental period contains $N_\lambda=I_0T_1/e$ electrons (here about $7.1\times10^4$), and at harmonic $h$ their fields add to $N_\lambda b_h$ times the single-electron field, where $b_h$ is the bunching factor. The bunch has $M$ identical periods, and because the current is periodic, the radiation of the periods interferes constructively only at $\omega=h\omega_1$ (the incoherent part, proportional to the number of electrons, is neglected),
\begin{equation}
\Big|\sum_je^{i\omega t_j}\Big|^2\;\longrightarrow\;M\omega_1N_\lambda^2\sum_h|b_h|^2\,\delta(\omega-h\omega_1),
\label{eq:comb}
\end{equation}
so the radiation is concentrated in a set of equally spaced lines, each with line shape $[\sin(\pi Mx)/(M\sin\pi x)]^2$ ($x=\omega/\omega_1-h$) and FWHM $0.886\,\hbar\omega_1/M$. For $M=3398$ this is 0.380~eV, the transform limit of Sec.~\ref{sec:train}.

Under phase matching, the radiation of the $N_\mathrm{s}$ segments is in phase at every line (Sec.~\ref{sec:segment}), and the single-electron $a_k$ is replaced by the sum over segments $\sum_ka_k(h)\,b_h^{(k)}/b_h$, where $b_h^{(k)}$ is the bunching factor when the beam reaches segment $k$. For unchanged microbunches this sum equals $N_\mathrm{s}\bar a_h$. Dispersion changes the bunching from segment to segment (Sec.~\ref{sec:width}). We describe its effect by the factor
\begin{equation*}
\eta_h=\frac{|\sum_ka_k(h)\,b_h^{(k)}|^2}{|\sum_ka_k(h)\,b_h|^2},
\end{equation*}
with $\eta_h=1$ for unchanged microbunches. Combining Eqs.~(\ref{eq:single1}) and (\ref{eq:comb}), the on-axis energy of line $h$ per period is
\begin{equation}
\frac{\mathrm{d}W_h}{\mathrm{d}\Omega}=\frac{\alpha\hbar\gamma^2h^2}{\pi^2}N_\mathrm{s}^2\bar a_h^2\eta_h\,N_\lambda^2|b_h|^2\omega_1 .
\label{eq:onaxis}
\end{equation}

Off axis, coherent radiation falls off rapidly with angle. Because the transverse beam size greatly exceeds $\gamma\lambda_h/(2\pi)$, the radiation of the electrons is coherent only within a narrow cone $\theta\lesssim\lambda_h/(2\pi\sigma_h)$, much narrower than the single-electron cone $1/\gamma$. If the single-electron angular distribution is taken as constant within this cone, the far-field amplitude of the coherent radiation is proportional to the Fourier transform $\tilde\rho_h(k_h\bm\theta)$ of the transverse distribution $\rho_h(\bm x)$ of the current density bunched at harmonic $h$, with $k_h=h\omega_1/c$. By Parseval's theorem the effective coherent solid angle is
\begin{equation}
\int\!\mathrm{d}^2\theta\,\frac{|\tilde\rho_h(k_h\bm\theta)|^2}{|\tilde\rho_h(0)|^2}
=\frac{(2\pi)^2}{k_h^2}\frac{\int|\rho_h|^2\mathrm{d}^2x}{|\int\rho_h\mathrm{d}^2x|^2}\equiv\frac{\pi}{k_h^2\sigma_h^2},
\label{eq:solidangle}
\end{equation}
which also defines the effective transverse source size $\sigma_h$ (the rms size for a Gaussian distribution). Averaging the actual single-electron angular distribution over the cone instead changes the line powers of the second to seventh harmonics by 1\%--4\% and that of the eighth harmonic, whose power is negligible, by $+29\%$; the fundamental is an exception, discussed at the end of this section. The on-axis energy scales as $h^2$ and the coherent solid angle as $h^{-2}$; the two cancel, and the line energy depends on $h$ only through $|b_h|$, $\bar a_h$, $\eta_h$, and $\sigma_h$. Multiplying Eq.~(\ref{eq:onaxis}) by the coherent solid angle, dividing by $T_1$, and inserting $\alpha\hbar=e^2Z_0/(4\pi)$ and $N_\lambda=I_0T_1/e$ gives Eq.~(5) of the main text,
\begin{equation}
\bar P_h=\frac{Z_0}{8\pi^3}\big(I_0|b_h|\big)^2\Big(\frac{\gamma\lambda_1N_\mathrm{s}}{\sigma_h}\Big)^2\bar a_h^2\eta_h .
\label{eq:power}
\end{equation}
The power scale of the beam is $Z_0I_0^2=6.0$~GW at 4~kA. The factor $(\gamma\lambda_1/\sigma_h)^2$, which measures the coherent cone relative to the single-electron cone $1/\gamma$, grows as the source shrinks, and the factor $N_\mathrm{s}^2$ arises from the in-phase addition over the segments.

Since the lines are phase locked to each other, their field amplitudes add directly when the pulse is synthesized; if all lines had the same angular distribution, the peak power would be $(\sum_h\sqrt{\bar P_h})^2$. The coherent cones of different harmonics differ in size, however, and only the overlapping parts of their angular distributions interfere in the angle-integrated power. For a Gaussian transverse distribution $\tilde\rho_h\propto\exp(-k_h^2\sigma_h^2\theta^2/2)$, the overlap integral of the far-field amplitudes of two lines defines the overlap factor $c_{hh'}$, so that
\begin{equation}
P_\mathrm{pk}=\sum_{h,h'}c_{hh'}\sqrt{\bar P_h\bar P_{h'}},\qquad
c_{hh'}=\frac{2hh'\sigma_h\sigma_{h'}}{h^2\sigma_h^2+h'^2\sigma_{h'}^2},
\label{eq:peak}
\end{equation}
with $c_{hh}=1$. In the actual beam the bunching at the higher harmonics is more concentrated near the axis, and the whole-bunch, slot-by-slot 3D far-field sum yields a smaller overlap than the Gaussian value. The correction factor, the ratio of the whole-bunch mean peak powers obtained with the actual and the Gaussian overlap, is 0.966 for a single U and 0.924 at 27 segments.

In Table~\ref{tab:power}, $(\gamma\lambda_1/\sigma_h)^2$ is 0.9--1.9, i.e., $\sigma_h$ is $4.6h$--$6.6h$ times $\gamma\lambda_h/(2\pi)$, and the coherent cone (rms divergence 2.6~\textmu rad at the third harmonic) is much narrower than $1/\gamma=64$~\textmu rad. For a single U ($N_\mathrm{s}=1$, $\bar a_h=a_U$, $\eta_h=1$) with lines up to $h=8$, Eq.~(\ref{eq:peak}) gives 4.9~MW with the Gaussian overlap and 4.7~MW with the actual overlap, compared with $4.5\pm1.7$~MW from Puffin, which includes the numerical noise of the macroparticles (Sec.~\ref{sec:train}). At 27 segments, with lines up to $h=8$ and $\eta_h$ included, the Gaussian overlap yields 2.40~GW and the actual overlap 2.22~GW, 5\% above the 2.11~GW of the coherent-summation model and 14\% above the 1.95~GW of Puffin. For the second and higher harmonics, Eq.~(\ref{eq:power}) predicts 17\% more energy and 11\% more peak power than the model; this difference is not analyzed further. The fundamental, by contrast, is underestimated by Eq.~(\ref{eq:power}). The on-axis couplings of U and W nearly cancel ($\bar a_1=0.039$), and the actual fundamental is mostly off-axis radiation. Averaged over the cone, the single-electron angular distribution at the fundamental is 13 times its on-axis value, so the assumption behind Eq.~(\ref{eq:power}) fails for the fundamental. The fundamental raises the mean peak power by 14\% in the model but only by 8\% in Eq.~(\ref{eq:power}). The two effects partly cancel ($1.11\times1.08/1.14=1.05$), which accounts for the 5\% difference above. Puffin lies another 8\% below the model, about half of which (4.6\%) is due to its underestimate of the fundamental (Sec.~\ref{sec:model}).

\begin{table}[!htb]
\caption{Factors of Eq.~(\ref{eq:power}) and line powers. $I_0|b_h|$ uses the quadratic mean of $|b_h|$ over the periods of the bunch body, $\sigma_h$ is the bunch-body average, and $\bar a_h$ is given in Table~\ref{tab:coupling} ($a_U$ for the row $N_\mathrm{s}=1$). $\eta_h$ is the value at 27 segments, calculated from the entrance beam in radial rings by inserting the energy--phase moments of each ring into the second-order expansion of $b_h^{(k)}$ in $k$ [including the correlation term of Eq.~(\ref{eq:width3}) and the path differences due to the electron angles] and weighting with $|\rho_h|^2$; it is not the uncorrelated approximation of Eq.~(\ref{eq:eta}).}
\label{tab:power}
\begin{ruledtabular}
\begin{tabular}{lcccccccc}
$h$ & 1 & 2 & 3 & 4 & 5 & 6 & 7 & 8\\
\hline
$I_0|b_h|$ (kA) & 1.964 & 1.355 & 0.993 & 0.728 & 0.523 & 0.365 & 0.247 & 0.163\\
$\sigma_h$ (\textmu m) & 14.1 & 13.0 & 12.3 & 11.7 & 11.2 & 10.8 & 10.3 & 9.8\\
$\eta_h$ & 1.21 & 1.29 & 1.20 & 1.00 & 0.75 & 0.51 & 0.31 & 0.18\\
$\bar P_h$, $N_\mathrm{s}=1$ (MW) & 0.155 & 0.285 & 0.275 & 0.178 & 0.081 & 0.025 & 0.006 & 0.001\\
$\bar P_h$, $N_\mathrm{s}=27$ (MW) & 7.0 & 170.0 & 233.9 & 131.6 & 37.7 & 5.6 & 0.4 & 0.02\\
\end{tabular}
\end{ruledtabular}
\end{table}

%% file: sm_s8.tex
\section{Pulse-width law}
\label{sec:width}

If the microbunches did not change in the alternating-period undulator, the field amplitude of line $h$ would be proportional to $N_\mathrm{s}\bar a_h|b_h|/\sigma_h$ [Eq.~(\ref{eq:power})], and the relative strengths of the lines would change only through $\bar a_h$. As the number of segments grows, $\bar a_h$ shifts from $a_U$ toward $(a_U+a_W)/2$. At the sixth to eighth harmonics $a_U$ is much larger than $a_W$ (Table~\ref{tab:coupling}), so as the fraction of W segments increases, the weight of the higher harmonics falls and the pulse broadens. If the entrance bunching is held fixed ($\eta_h=1$), the pulse width synthesized with Eq.~(\ref{eq:peak}) grows from 550~zs at $N_\mathrm{unit}=2$ to 580~zs at $N_\mathrm{unit}=14$; the rest of the simulated broadening arises from the evolution of the microbunches.

Because the electrons exchange almost no energy with the radiation (Sec.~\ref{sec:model}), only the intrinsic dispersion of the segments acts on the microbunches. The slippage scales as $S_k\propto\gamma^{-2}$, so a relative energy deviation $\delta$ changes the slippage of an electron in segment $k$ by $-2\delta S_k$, i.e., the dispersion of the segment is $R_{56,k}=2S_k$. Under phase matching the slippage per pair is $2\lambda_1$, or $\lambda_1$ per segment on average, and the dispersion accumulated up to the midpoint of segment $k$ is about $2k\lambda_1$. The longitudinal position of the electron therefore changes by $2k\lambda_1\delta$ and its phase at harmonic $h$ by $4\pi hk\delta$. If $\delta$ is independent of the position of the electron within the microbunch and Gaussian distributed with rms $\sigma_\delta$, averaging over the electrons gives
\begin{equation}
b_h^{(k)}=b_h\big\langle e^{-i4\pi hk\delta}\big\rangle=b_h\,e^{-8\pi^2h^2k^2\sigma_\delta^2}.
\label{eq:bk}
\end{equation}
The phase spread reaches 1~rad after $N_h=1/(4\pi h\sigma_\delta)$ segments, and the higher harmonics, with smaller $N_h$, debunch first. The output pulse is the sum of the fields of the $N_\mathrm{s}$ segments, and the field amplitude of line $h$ is proportional to $\sum_ka_k(h)\,b_h^{(k)}$, or to $\sum_kb_h^{(k)}$ when the couplings of the segments are replaced by their mean $\bar a_h$. For $N_\mathrm{s}\lesssim N_h$, expanding the exponential and averaging $k^2$ over the segments ($N_\mathrm{s}^2/3$) gives
\begin{equation}
\eta_h\simeq\exp\!\Big[-\frac43\big(2\pi hN_\mathrm{s}\sigma_\delta\big)^2\Big].
\label{eq:eta}
\end{equation}

The pulse width is set by how the line amplitudes are distributed over harmonic order. A single line gives a constant power; two equal adjacent lines in phase give a power varying as $1+\cos\omega_1t$ with FWHM $T_1/2$; the more lines contribute and the broader their distribution, the shorter the pulse. Let the field amplitude of line $h$ be $A_h$ ($A_h=\bar P_h^{1/2}$ for the angle-integrated power). When all lines are in phase, the power envelope within one period is $P(\theta)=\sum_{h,h'}A_hA_{h'}c_{hh'}\cos[(h-h')\theta]$ with $\theta=\omega_1t$, and its curvature at the peak is $P''(0)=-2\Delta h^2P(0)$ with
\begin{equation}
\Delta h^2=\frac{\sum_{h,h'}A_hA_{h'}c_{hh'}(h-h')^2}{2\sum_{h,h'}A_hA_{h'}c_{hh'}},\qquad
\tau\approx\frac{\sqrt{\ln2}}{\pi}\,\frac{T_1}{\Delta h}\approx0.265\,\frac{T_1}{\Delta h},
\label{eq:tauDh}
\end{equation}
where the second expression extrapolates the curvature to the half maximum for a Gaussian shape. On axis ($c_{hh'}=1$), $\Delta h^2$ is the variance of the harmonic order weighted by the field amplitudes. Inserting the lines for a small number of segments yields the initial pulse width $\tau_0$.

Dispersion weakens the higher harmonics more, which narrows the distribution of the lines and broadens the pulse. By Eq.~(\ref{eq:eta}), the field amplitude of line $h$ is multiplied by $\eta_h^{1/2}=\exp[-\tfrac23(2\pi hN_\mathrm{s}\sigma_\delta)^2]$, which is equivalent to applying a Gaussian window centered at $h=0$ to the line distribution. If the line distribution is itself approximately Gaussian, the product of the two Gaussians is again Gaussian with the inverse variances added, so $\Delta h^{-2}$ increases by $\tfrac43(2\pi\sigma_\delta N_\mathrm{s})^2$, and Eq.~(\ref{eq:tauDh}) gives
\begin{equation}
\tau^2=\tau_0^2+\kappa^2N_\mathrm{s}^2,\qquad
\kappa=4\sqrt{\frac{\ln2}{3}}\,T_1\sigma_\delta\approx1.92\,T_1\sigma_\delta ,
\label{eq:width}
\end{equation}
which is Eq.~(6) of the main text. In the time domain this corresponds to convolving the field of segment $k$ with an arrival-time spread of rms $2kT_1\sigma_\delta$. Averaging over $N_\mathrm{s}$ segments increases the variance of the field envelope by $(2T_1\sigma_\delta)^2N_\mathrm{s}^2/3$ and the square of the power FWHM by $\tfrac{16\ln2}{3}T_1^2\sigma_\delta^2N_\mathrm{s}^2=\kappa^2N_\mathrm{s}^2$, the same result.

In the simulated beam, the energy of an electron is correlated with its position within the microbunch, and the line amplitudes do not follow a Gaussian distribution. In an FEL near saturation the base of each current spike is still under-compressed, so dispersion first increases the bunching at the low harmonics, while the tip of the spike is already close to maximum compression and the higher harmonics concentrated there begin to decay at once. Let $\theta_j=\omega_1t_j$ be the phase of an electron, $\mu_h=\langle\delta\,e^{ih\theta}\rangle/\langle e^{ih\theta}\rangle$ the energy deviation weighted by the bunching at harmonic $h$, and $m_h=\mathrm{Im}\,\mu_h$ ($m_h>0$ for under-compression; in our beam $m_h$ decreases with $h$). Then $b_h^{(k)}=\langle e^{ih\theta-i4\pi hk\delta}\rangle$, which to first order in $k$ is $b_h(1-i4\pi hk\mu_h)$, so that $|b_h^{(k)}|\simeq|b_h|(1+4\pi hk\,m_h)$ varies linearly with $k$. Averaging over the segments ($\langle k\rangle\simeq N_\mathrm{s}/2$) adds to $\ln\eta_h$ a term $4\pi hN_\mathrm{s}m_h$ that grows linearly with the number of segments. If $m_h$ decreases linearly with $h$, $m_h\simeq m_0-m'(h-h_0)$, where $h_0$ is the central harmonic of the line distribution and $m_0$ the value of $m_h$ at $h_0$, the same Gaussian-window argument gives
\begin{equation}
\tau^2\approx\tau_0^2+\beta N_\mathrm{s}+\kappa^2N_\mathrm{s}^2,\qquad \beta=\frac{4\ln2}{\pi}\,m'T_1^2 .
\label{eq:width3}
\end{equation}
Equations~(\ref{eq:width}) and (\ref{eq:width3}) are both derived for Gaussian line distributions, whereas only the lines $h=1$--8 contribute here, so their coefficients are order-of-magnitude estimates.

For our beam $\sigma_\delta=1.12\times10^{-3}$ and $1.92\,T_1\sigma_\delta=6.1$~zs. Inserting the line energies from Puffin at $N_\mathrm{unit}=2$ ($h=1$--8) with the Gaussian overlap into Eq.~(\ref{eq:tauDh}) gives $\Delta h_0\approx1.35$ and $\tau_0\approx558$~zs, compared with the simulated mean of 567~zs; the single-U lines give 498~zs, compared with the simulated 546~zs, so the Gaussian extrapolation of Eq.~(\ref{eq:tauDh}) is accurate only to about 10\%. The simulated mean pulse width grows from 567~zs at $N_\mathrm{unit}=2$ to 656~zs at $N_\mathrm{unit}=14$; about 30~zs of this growth is due to the change in $\bar a_h$ and about 60~zs to the evolution of the microbunches. A fit of Eq.~(\ref{eq:width}) to the mean pulse widths for $N_\mathrm{unit}=2$--14 yields $\tau_0=586$~zs and $\kappa=11.5$~zs with an rms residual of 7.3~zs (about 1.2\%), and the residuals (fit minus simulation) show a systematic trend ($+19$~zs at $N_\mathrm{unit}=2$, about $-6$~zs in the middle, and $+8$~zs at $N_\mathrm{unit}=14$). In this range the mean pulse width grows almost linearly with the number of segments [$(565+3.41N_\mathrm{s})$~zs, residual 2.8~zs], and a fit of Eq.~(\ref{eq:width3}) gives a negative coefficient of the quadratic term. The linear term of the fit contains both the change in $\bar a_h$ and the energy--position correlation ($\eta_2$, $\eta_3>1$ in Table~\ref{tab:power}, i.e., under-compressed spike bases), and $\kappa$ indicates only the order of magnitude of the broadening. At 27 segments, $N_\mathrm{s}$ exceeds $N_h$ of the third and higher harmonics ($N_h=24$, 18, 14, and 12 for $h=3$--6), and the expansion of Eq.~(\ref{eq:eta}) is only approximate.

%% file: sm_s9.tex
\section{Tolerances}
\label{sec:tol}

All errors reduce to changes in the slippage that the electrons accumulate up to the segment midpoints. An energy offset $\delta_0$ of the entire beam, with $\lambda_1$ fixed by the seed, changes the slippage accumulated from the entrance to the midpoint of segment $k$, $S^{(0)}_k+S_k/2$ (Sec.~\ref{sec:model}), by $-2(S^{(0)}_k+S_k/2)\delta_0$. Over 27 segments this change differs by $52\delta_0\lambda_1$ between the first and last midpoints. When $\lambda_1$ is instead tuned with the beam energy, phase matching is preserved automatically (see the main text). A field error $\epsilon=\delta K_W/K_W$ common to all W segments changes the slippage of each W by $c_K\epsilon S_W$, with $c_K=(5K_W^2/6)/(1+5K_W^2/12)=1.80$, and the change differs by $41\epsilon\lambda_1$ between the first and last midpoints. A longitudinal position error $\Delta z$ of a segment changes only the drift slippage upstream of it, by $\Delta z/(2\gamma^2)$, or 2.04~pm per millimeter. Inserting the corresponding phase errors into the coherent superposition of the harmonic fields of the whole bunch (the line sum of Sec.~\ref{sec:power}, with the bunching factor of each segment taken from the entrance beam and the angle integral for a Gaussian source) yields the results in Table~\ref{tab:tol}. The electrons forming the microbunches have a mean energy slightly below the slice mean and thus slip somewhat more than designed, shifting the peak-power maximum to $\delta_0\approx+4\times10^{-4}$ or $\epsilon\approx-5\times10^{-4}$, where the peak power is 1.9\% higher than at the design point. For an offset of $10^{-3}$ from the optimum, the peak power drops by 6\%--11\%. The tolerances on the beam energy and on the W field are therefore of order $10^{-3}$, comparable to the one-dimensional Pierce parameter $\rho=1.8\times10^{-3}$ of the upstream FEL~\cite{Bonifacio1984} (Table~\ref{tab:beam}).

\begin{table}[!htb]
\caption{Sensitivity of the phase matching to errors (27 segments; ratios of whole-bunch means, with the design point matched at the mean beam energy set to 1). The random errors are independent Gaussian errors of the segments, with the rms value given under ``Size''; their results are means $\pm$ rms variations over 200 random realizations; --, not computed.}
\label{tab:tol}
\begin{ruledtabular}
\begin{tabular}{llccc}
Error & Size & Pulse energy & Peak power & Change in FWHM\\
\hline
Beam energy $\delta_0$ & $-5\times10^{-4}$ / $+5\times10^{-4}$ & 0.937 / 1.019 & 0.928 / 1.018 & $+0.7\%$ / $+0.4\%$\\
 & $-1\times10^{-3}$ / $+1\times10^{-3}$ & 0.839 / 0.991 & 0.814 / 0.980 & $+2.6\%$ / $+1.6\%$\\
 & $-2\times10^{-3}$ / $+2\times10^{-3}$ & 0.590 / 0.819 & 0.526 / 0.773 & $+11.8\%$ / $+6.7\%$\\
Field of all W segments, $\epsilon$ & $-5\times10^{-4}$ / $+5\times10^{-4}$ & 1.019 / 0.953 & 1.019 / 0.947 & $+0.2\%$ / $+0.4\%$\\
 & $-1\times10^{-3}$ / $+1\times10^{-3}$ & 1.008 / 0.883 & 1.003 / 0.866 & $+1.0\%$ / $+1.6\%$\\
 & $-2\times10^{-3}$ / $+2\times10^{-3}$ & 0.906 / 0.697 & 0.876 / 0.649 & $+4.1\%$ / $+6.9\%$\\
Random field errors of the segments & $1\times10^{-3}$ & -- & $0.991\pm0.023$ & --\\
 & $3\times10^{-3}$ & -- & $0.911\pm0.101$ & --\\
Random longitudinal position errors & 1~mm & -- & $0.997\pm0.003$ & --\\
\end{tabular}
\end{ruledtabular}
\end{table}

%% file: sm_s10.tex
\section{Feasibility estimates}
\label{sec:apps}

The lines from the alternating-period undulator are phase locked to each other and include both odd and even harmonics, as $\omega$/$2\omega$ coherent control requires. We take the sulfur 1s shell as an example; its K-shell ionization energy $I_K$, the K edge at 2.472~keV, lies between $\hbar\omega_1$ and $2\hbar\omega_1$. One-photon ionization by the second harmonic and two-photon ionization by the fundamental both yield 440-eV photoelectron waves of opposite parity, and their interference produces a forward--backward asymmetry of the photoelectron emission along the polarization direction that depends on the relative phase of the two lines~\cite{Prince2016}. Table~\ref{tab:w2w} lists estimated rates of the two channels from the line energies per pulse at the exit (second harmonic 0.391~nJ; fundamental 59.6~pJ from Puffin and 221~pJ from the model). Because the two-photon cross section of sulfur 1s has not been measured, we obtain two estimates from hydrogenic $Z^{-6}$ scaling of the theoretical (about $10^{-56}$~cm$^4$\,s) and measured ($7\times10^{-54}$~cm$^4$\,s) values for Ne$^{8+}$~\cite{Doumy2011}. This scaling assumes the same reduced photon energy, whereas $\hbar\omega_1/I_K=0.59$ for sulfur, so the two values only indicate the possible range. One-photon cross sections are taken from xraylib~\cite{Schoonjans2011}.

In a focal spot of 1-\textmu m radius, the one-photon K-ionization probability is $6\times10^{-3}$ per atom per bunch (one train of 3398 pulses), still in the perturbative regime. At a gas density of $10^{16}$~cm$^{-3}$ over 1~mm, each bunch produces about $2\times10^5$ K photoelectrons, and resolving the least favorable contrast of $1.7\times10^{-4}$ at $3\sigma$ takes about 1500 bunches. Because the fundamental is mostly off-axis radiation (Sec.~\ref{sec:power}), its focal spot is larger than those of the higher harmonics, and the actual contrast is lower still. The relative phase of the two channels, $2\varphi_1-\varphi_2$ ($\varphi_h$ is the phase of line $h$), is set by the same microbunches; its rms variation along the bunch is only 0.024~rad after a single U and 0.013~rad at the exit. Helium disperses $\hbar\omega_1$ and $2\hbar\omega_1$ differently, and a 3.5-cm-long helium cell at 1~bar scans this phase over $2\pi$ with 99\% transmission.

The same lines can also be used for resonant strong-field (Rabi) coupling. Tuning $\lambda_1$ to 0.8385~nm brings the second harmonic into resonance with the argon K$\alpha_1$ transition (2957~eV). If the second harmonic retains its 0.391~nJ per pulse at this wavelength, focusing it to a 100-nm radius yields a Rabi frequency $\Omega$ with $\hbar\Omega=2.9$~eV, 4.4 times the natural width of the K hole~\cite{Campbell2001,VinasBostrom2018}, so that a population inversion (a $\pi$ rotation, about 0.71~fs) is completed within one hole lifetime (about 1~fs, or 357 periods). In the same focal spot, the lines of the alternating-period undulator ionize argon nonresonantly with a probability of $2\times10^{-4}$ per pulse, or 0.07 within one K-hole lifetime. Over the whole train of 3398 pulses the expected number of ionizations is about 0.7, so an atom is ionized with a probability of about one half. The fundamental of the upstream FEL (14~GW, Table~\ref{tab:beam}) is much stronger than the radiation of the alternating-period undulator and must first be separated by the kick and aperture described in the main text.

\begin{table}[!htb]
\caption{$\omega$/$2\omega$ interference in sulfur 1s (lines at the exit, uniform focal spot of 1-\textmu m radius). $\Gamma_1=6.5\times10^{11}$~s$^{-1}$ is the one-photon K-ionization rate of the second harmonic, $\Gamma_2$ the two-photon K-ionization rate of the fundamental, and $\sigma^{(2)}$ the two-photon cross section; the contrast is the maximum forward--backward asymmetry along the polarization direction, $2\sqrt{\Gamma_1\Gamma_2}/(\Gamma_1+\Gamma_2)$.}
\label{tab:w2w}
\centering\begin{minipage}{0.72\textwidth}
\begin{ruledtabular}
\begin{tabular}{lccc}
Fundamental per pulse & $\sigma^{(2)}$ (cm$^4$\,s) & $\Gamma_2/\Gamma_1$ & Contrast\\
\hline
59.6~pJ (Puffin) & $6\times10^{-58}$ & $7.5\times10^{-9}$ & $1.7\times10^{-4}$\\
 & $4\times10^{-55}$ & $5.2\times10^{-6}$ & $4.6\times10^{-3}$\\
221~pJ (model) & $6\times10^{-58}$ & $1.0\times10^{-7}$ & $6.4\times10^{-4}$\\
 & $4\times10^{-55}$ & $7.2\times10^{-5}$ & $1.7\times10^{-2}$\\
\end{tabular}
\end{ruledtabular}
\end{minipage}
\end{table}